\documentclass[manuscript,screen]{acmart}
\AtBeginDocument{%
  }

\acmJournal{ToCHI}
\setcopyright{acmlicensed}
\copyrightyear{2026}
\acmYear{2026}
\acmISBN{978-1-4503-XXXX-X/2018/06}

\usepackage{booktabs}
\usepackage{array}
\usepackage{longtable}
\usepackage{ragged2e}
\usepackage{subcaption}
\usepackage{caption}
\usepackage{graphicx}
\usepackage[inline]{enumitem}
\usepackage{tabularx}
\usepackage{array}
\usepackage{booktabs}
\usepackage{etoolbox}
\AtBeginEnvironment{table}{\small}
\AtBeginEnvironment{table*}{\small}
\usepackage{float}

\usepackage{threeparttable}

\newcolumntype{L}[1]{>{\RaggedRight\arraybackslash}p{#1}}

\begin{document}

\title{Useful to Me, Harmful to Society: Young Adults' LLM Use, Purpose Repertoires, and Assessments of Societal Impact}

\author{Eve Spiro}
\authornote{Both authors contributed equally to this research.}
\email{eas311@case.edu}
\orcid{0009-0008-1331-5366}
\affiliation{%
  \institution{SaPHaRI Lab, Human Fusions Institute, Case Western Reserve University}
  \city{Cleveland}
  \state{Ohio}
  \country{USA}
}

\author{Sahar Kapasi}
\orcid{0009-0008-8354-3444}
\authornotemark[1]
\affiliation{%
  \institution{SaPHaRI Lab, Human Fusions Institute, Case Western Reserve University}
  \city{Cleveland}
  \state{Ohio}
  \country{USA}}
\email{saharkapasi@gmail.com}


\author{Arin Connell}
\affiliation{%
  \institution{Department of Psychological Sciences, Case Western Reserve University}
  \city{Cleveland}
  \state{Ohio}
  \country{USA}}
\email{amc76@case.edu}

\author{Alexis E. Block}
\orcid{0000-0001-9841-0769}
\affiliation{%
  \institution{SaPHaRI Lab, Human Fusions Institute, Case Western Reserve University}
  \city{Cleveland}
  \state{Ohio}
  \country{USA}}
\email{alexis.block@case.edu}

\renewcommand{\shortauthors}{Spiro et al.}

\begin{abstract}

 Large language models (LLMs) have become embedded in young adults' academic, professional, and personal lives, yet using these systems does not necessarily mean endorsing their broader impact on society. We conducted a cross-sectional, mixed-methods survey of 357 U.S.-based young adults (ages 18--26) to characterize their self-reported use across intensity, breadth of access, and purpose to examine how these characteristics relate to their perceptions of LLMs' impact on society. Of the 357 participants, 231 reported using LLMs. An exploratory factor analysis suggested two broad purpose dimensions: task-oriented use and personal-oriented use. Nearly half of all LLM users reported purposes spanning both dimensions, indicating that task- and personal-oriented uses commonly coexist. LLM users evaluated LLMs' impact on society more favorably than non-users, although 45\% of users still rated LLMs as harmful to society. Among LLM users, societal impact evaluation ratings were associated with gender, relative use intensity, and reported purpose dimension. Of the 113 participants who provided an optional open-ended reflection, many expressed both positive and negative views, describing personal benefits alongside concerns about overreliance, epistemic risk, educational consequences, environmental costs, and institutional power. These findings demonstrate the importance of measuring LLM use, personal usefulness, and societal impact evaluation as related but distinct constructs. 

\end{abstract}




\maketitle

\section{Introduction}

Large language models (LLMs) became widely accessible to the general public following the release of ChatGPT in 2022. Since then, LLMs have changed the ways in which we access information, complete tasks, solve problems, and interact socially \cite{bharathi2024analysis, malfacini2025impacts}. However, using a technology may not be the same as endorsing it. Whether personal usefulness and evaluation of societal effects align is an open question. 

Young adults (ages 18--26) are an important population in which to examine these emerging patterns. They report some of the highest rates of AI adoption while navigating significant academic, occupational, and relational transitions characteristic of this developmental period \cite{apnorc2025youngadults}. Prior work documents their use of LLMs for educational support and task completion \cite{serhan2024integrating, baek2024chatgpt, abbas2024harmful, angrisani2026gaps}, as well as for support with social and emotional conflict \cite{mcbain2025use, young2024role}. A variety of concerns have arisen regarding the potential effects of sustained LLM use on cognition, socialization, and mental health in the young adult population \cite{li2026cognitive, sun2026ai, moore2025expressing}. Characterizing young adults' LLM use and how they evaluate them is a prerequisite for assessing these concerns.

However, quantifying LLM use is difficult because the conversational qualities that contributed to their adoption also produce substantial variation in how they are used. One system can serve multiple purposes and support interactions of widely varying length and structure. Some conversations may be short, fact-finding engagements, while others may consist of an extended conversation that is paused and resumed over time. The same person may use an LLM to edit a document, plan a task, make a decision, or seek reassurance about a personal concern. Measures based solely on time or frequency of access can obscure these differences. Thus, a multidimensional account must consider how often people use LLMs, how long their sessions last, which services and interfaces they use, and the purposes for which they engage with them. Compounding this difficulty, is that young adults' LLM use is a moving target. The underlying models, the products and platforms available, and the behaviors they support are changing rapidly, so any characterization describes a particular moment in time, rather than a stable pattern. This challenge makes it important to measure use broadly, across intensity, breadth of access, and purpose at once, so that a snapshot taken now can serve as a point of reference even as specific tools and practices change.

Prior research has provided detailed accounts of LLM use in particular contexts, especially education \cite{serhan2024integrating,abdallah2025systematic,baek2024chatgpt} and mental-health support \cite{mcbain2025use,hoffman2024understanding, park2026college}. Broader surveys have also measured constructs such as frequency, perceived helpfulness, or reasons for use \cite{mcbain2025use, angrisani2026gaps, stohr2024perceptions}, and conceptual work has distinguished instrumental use of LLMs from more relational forms of engagement \cite{yankouskaya2025llm, shi2026stumbling}. However, purpose, intensity, and evaluation are typically measured separately, which makes it difficult to determine how everyday LLM use across contexts relates to a person's evaluation of the technology's societal effects. Examining these contexts separately cannot establish whether task-oriented and personal-oriented use coexist within the same users, or whether a broader reported range occurs alongside intensive engagement. 

We conducted a cross-sectional, mixed-methods survey of 357 U.S.-based young adults ages 18--26. Of these, 231 (64.7~\%) reported using LLMs. We characterized their engagement across three overarching dimensions: \textit{intensity of use} (including frequency and session duration), \textit{purpose of use}, and \textit{breadth of access} (including the services and device-interface combinations used). We used exploratory factor analysis to examine which reported purposes co-occurred and an ordinal logistic regression to examine associations between engagement characteristics and participants' societal impact evaluation (SI evaluation) of LLMs, accounting for demographic characteristics. To complement the quantitative analyses, we analyzed 113 optional open-ended reflections to examine the concerns, tensions, and reasoning expressed by the self-selected subset of participants who chose to elaborate on their views.

This approach extends prior work by examining task-oriented and personal-oriented uses within a common sample and situating those purposes alongside multiple measures of engagement. It also connects behavioral patterns with both structured SI evaluations and participants' explanations of those evaluations. This combination provides a comprehensive account of young adults' reported engagement than frequency, purpose, or SI evaluation measures considered in isolation.

Our findings show substantial variation in how young adults engage with and evaluate LLMs. Reported engagement was frequent and multi-purpose rather than specialized. The exploratory factor analysis identified two exploratory purpose dimensions: \textit{task-oriented use} and \textit{personal-oriented use}. Nearly half of LLM users (111/231, 48.1~\%) reported at least one purpose associated with each dimension, indicating that task-oriented and personal-oriented use purposes commonly co-occurred. 

LLM users had more favorable SI evaluations than non-users, although 45.0~\% (104/231) of users rated these systems as harming society. In the open-ended reflections, accounts of personal benefit frequently appeared alongside concerns about acceptable delegation, cognitive and educational consequences, environmental costs, institutional power, and the difficulty of opting out.

This work makes three contributions. \textit{First}, it provides a multidimensional description of young adults' self-reported LLM use across intensity of use, breadth of access, and purpose of use within a common sample. \textit{Second}, it provides an exploratory analysis of which reported purposes co-occur and how those patterns are associated with intensity and breadth of engagement. \textit{Third}, it provides a mixed-methods account of why personal use, personal usefulness, and evaluation of societal effects should be measured as related but distinct constructs.

Thus, our findings motivate more precise measurement that distinguishes intensive engagement from impaired control and functional consequences.

The remainder of the paper reviews research on young adults' LLM use, problematic technology reliance, and relational affordances (Section~\ref{sec:related}); presents our overarching research goals and questions (Section~\ref{sec:hypotheses}); describes our mixed-methods survey and analyses (Section~\ref{sec:methods}); presents the quantitative and qualitative findings (Section~\ref{sec:results}); and concludes by discussing implications and limitations (Section~\ref{sec:discussion}), and identifying directions for future research (Section~\ref{sec:conclusion}).
\section{Related Work}
\label{sec:related}
Large language models (LLMs) are increasingly used as productivity tools, sources of advice, and news \cite{PewResearch2026AI}, but also as conversational partners and informal forms of emotional, social, or mental health support \cite{mcbain2025use}. These purposes are not necessarily independent: the same person may use an LLM as a productivity tool in one interaction and as a source of personal advice or reassurance in another. Similarly, one user may have short interactions with LLMs on a daily basis, while others may hold prolonged conversations more infrequently. Thus, understanding LLM use requires more than an aggregate measure of how often people use these systems. It also requires attention to the purposes, duration, platforms, modalities, and perceived roles that characterize their use. We review research on young adults' LLM use, conceptual approaches to problematic technology use and LLM reliance, and the relational affordances that may distinguish personal-oriented use. Then, we identify the need for a multidimensional, within-sample account of young adults' use patterns and their evaluations of LLMs' societal effects.

\subsection{Young adults' everyday LLM use}
Young adults are historically among the most rapid adopters of emerging digital technologies such as smartphones and social media \cite{olson2011diffusion, pew2022techadoption} and similarly report high rates of AI use \cite{apnorc2025youngadults, pew2025internet, pew2025socialmedia}. In 2025, nearly half of all ChatGPT messages were sent by adults under 26 \cite{chatterji2025people}. This LLM use coincides with transitions in education, employment, and relationships \cite{wood2017emerging, chatterjee2021emerging}, as well as changes to cognition and decision-making \cite{perry1999forms, arnett2015oxford}, making young adulthood an important period in which to examine how these systems become integrated into everyday routines. 

Existing work documents young adults' use of LLMs for writing, studying, programming, and coursework \cite{serhan2024integrating, baek2024chatgpt, abbas2024harmful, angrisani2026gaps, abdallah2025systematic}. This literature shows that LLMs are becoming embedded in higher education and may offer benefits such as assistance with learning and task completion, although their use may also be associated with concerns about self-efficacy, cognitive offloading, and academic practice \cite{yang2026impact}. 

Young adults also use LLMs outside academic and occupational tasks, including for information retrieval, advice, personal reflection, companionship, and emotional or mental-health support \cite{feng2025effectiveness,song2025typing,gabriel2024can}. In studies of support-oriented use, participants often describe LLMs as accessible, private, continuously available, and nonjudgmental, particularly when interpersonal or professional support is difficult to access \cite{park2026college,young2024role,hoffman2024understanding}. These perceived benefits may make support available to people who might not otherwise seek it, but they do not ensure that a system can recognize risk, maintain appropriate boundaries, or provide reliable guidance. General-purpose LLMs lack the accountability of professional care, and evaluations indicate that their responses can become unreliable in complex, high-risk, or prolonged mental-health interactions \cite{arnaiz2026between,lee2026mhsafeeval,badawi2026can,huang2026therapygym,grabb2024risks}.

However, centering a single context can obscure how different purposes coexist within the same users and how those purposes relate to broader patterns of engagement. We consequently have less evidence about whether task-oriented and personal-oriented uses are associated with different frequencies, session durations, modes of access, platform choices, or societal impact evaluations within a common young-adult sample. This level of detail is important because prior work on social media and problematic technology use suggests that patterns such as multi-platform engagement, habitual checking, and movement across interfaces may reveal more than aggregate use frequency alone \cite{wangqu2024media}. Whether analogous patterns are meaningful for LLM use remains an open question.

\subsection{From use intensity to problematic reliance}

Research on problematic social media, internet, and gaming use among young adults cautions against treating time or frequency alone as evidence of harm. Implications of technology also depend on patterns of use \cite{wangqu2024media, paik2017gaming}, users' motivations \cite{kardefelt2014conceptual, miranda2023addiction}, displacement of other activities \cite{caplan2007online, przybylski2017large}, perceived control \cite{blachnio2023self, reinecke2022self}, and emotional or functional consequences \cite{griffiths2005components, brown2025rethinking}. Work on digital wellbeing similarly suggests that moderate use is not necessarily harmful and that different forms of engagement can have different relationships with wellbeing \cite{przybylski2017large,wangqu2024media,paik2017gaming}. Thus, intensive use may reflect productive integration, problematic reliance, or both, depending on what the person uses a system for and how that use affects the rest of their life.

This distinction is especially important for general-purpose LLMs. Frequent use may be expected for a student or professional who relies on an LLM for routine programming or writing assistance. The same frequency could have different implications when a user experiences the system as indispensable for emotional reassurance, interpersonal decision-making, or social support. Purpose alone is not evidence of harm. Emotional-support use may be helpful, and productivity use may involve substantial cognitive reliance. Rather, frequency and purpose provide complementary information for identifying patterns that warrant closer investigation. 

Recent work has adapted concepts from behavioral addiction research to assess problematic LLM use, including loss of control, mood modification, tolerance, and withdrawal \cite{griffiths2005components, yu2024development, al2026artificial, yankouskaya2025can}. This framing remains contested. \citet{kardefelt2014conceptual} cautions that compensatory technology use can be mislabeled as pathology, while \citet{ciudad2025people} similarly argue that frequent ChatGPT use should not be called addiction without evidence of impaired control or functional impairment. These critiques are particularly relevant to technologies that serve legitimate academic and professional functions.

Other work conceptualizes reliance without assuming pathology. The LLM-D12 scale \cite{yankouskaya2025llm} distinguishes \textit{instrumental dependency}, including reliance on an LLM for decision-making, cognitive offloading, or task support, from \textit{relationship dependency}, in which the system is experienced as socially meaningful or companion-like \cite{yankouskaya2025llm}. This distinction highlights that reliance can take multiple forms and need not be dysfunctional. At the same time, emerging interview and longitudinal research suggests that instrumental and relational uses can overlap or change over time \cite{liu2026usefulness, shi2026stumbling, pataranutaporn2025my, xie2023friend}. For example, interactions that begin around work or productivity may also become conversations about stress, relationships, or personal decisions. This evidence motivates examining multiple purposes together without assuming that one purpose inevitably progresses into another.

Existing dependence instruments measure important subjective experiences, but they do not necessarily provide a granular description of everyday engagement across session duration, breadth of access, and purpose. Conversely, behavioral measures such as frequency and duration cannot by themselves establish problematic dependence. Studying these dimensions together can identify patterns relevant to theories of LLM reliance while reserving conclusions about impairment and causal development for longitudinal research designed to assess them directly.

\subsection{Relational affordances and support-oriented use}

LLM interfaces differ from many earlier productivity tools because they respond conversationally and adapt their language to the user's input in ways that increase user engagement \cite{kran2025darkbench, coda2023inducing}. Features such as natural language, first-person expression, conversational memory, voice, and personalized responses can increase social presence and encourage users to attribute human-like qualities or understanding to a system \cite{bickmore2005establishing, caporael1986anthropomorphism, bhatti2026anthropomorphizing, akbulut2024all, manoli2025characterizing, shu2026human}. 
These affordances can improve perceived usability \cite{araujo2018living}, warmth, and empathy \cite{al2022effect} and may make people more willing to disclose personal information \cite{smith2025can, fu2026consumers}, which helps explain why some users experience an LLM as more than an information-retrieval or task-completion tool \cite{anam2025prompt, brynjolfsson2025generative}. However, perceived understanding can exceed a system's actual competence, accountability, or ability to respond appropriately \cite{xie2023friend, skjuve2021my, sun2026friendly, landerberg2026trust, hung2026parasocial}. Related work on sycophancy highlights a similar tension, as models may agree with a user or endorse their interpretation even when disagreement or correction would be more appropriate \cite{fanous2025syceval, sharma2024towards, ye2026counts, cheng2026sycophantic, rathje2025sycophantic}. 

The present study does not evaluate model responses or measure exposure to sycophancy. Because general-purpose LLMs present these affordances regardless of purpose, this literature instead motivates separating personal-oriented use from task-oriented use within a common sample.
\section{Research Goals and Questions}
\label{sec:hypotheses}

People use general-purpose LLMs across overlapping academic, professional, informational, social, and personal contexts. Use, personal usefulness, and evaluation of societal effects are distinct constructs, yet few studies measure intensity, purposes, breadth of access, and societal impact evaluation together in the same sample. As a result, less is known about how multiple purposes coexist within the same users, or how those patterns relate to how users evaluate the technology's effects on society.

The goal of this study is to provide a multidimensional account of young adults' self-reported LLM use and perceptions. We examine how often and for how long young adults use LLMs, which services and interfaces they use, and the purposes for which they engage with these systems. We also investigate patterns of co-occurrence among reported purposes, and how those patterns relate to intensity of use and breadth of access. Finally, we examine how participants evaluate LLMs' effects on society and, among those who provided optional open-ended comments, the considerations underlying those evaluations. 

Our analyses are exploratory and associational. This study was not designed to measure LLM dependence, impaired control, or functional consequences, to determine whether intensive use is harmful, or to establish causal relationships among use patterns and societal impact evaluations. 

We characterize LLM engagement across three overarching dimensions: \textit{intensity of use}, including frequency and session duration; \textit{breadth of access}, including the services or platforms and device-interface combinations used; and \textit{purposes of use}. The associations we identify are intended to inform the design of future studies that measure LLM reliance directly.

Thus, we address the following research questions:

\begin{itemize}[nosep, labelwidth=2.5em, labelsep=0.5em, align=left]
    \item[\textbf{RQ1:}] How do U.S.-based young adults report using LLMs across intensity of use, breadth of access, and purposes of use?
    \item[\textbf{RQ2:}] Which purposes of LLM use co-occur, and how are reported purpose repertoires associated with intensity and breadth of engagement?
    \item[\textbf{RQ3:}] How do young adults evaluate LLMs' effects on society, and what considerations do participants who provide open-ended comments use to explain their evaluations? 
    \item[\textbf{RQ4:}] How are young adults' reported engagement characteristics associated with their societal impact evaluation ratings?
\end{itemize}
\section{Methods}
\label{sec:methods}
We conducted a cross-sectional online questionnaire to investigate young adults' (ages 18-26) self-reported use characteristics and evaluations of LLMs' societal effects. This study was approved by our institution's Institutional Review Board. 

\subsection{Recruitment and Participation}

Participants were recruited via the online survey distribution platform ResearchMatch between 6 November 2025 and 12 January 2026. Due to the geographic scope restriction of the recruitment platform, all participants were United States residents. First, prospective participants completed a brief screening survey to determine their eligibility. Participants were eligible if they were between 18 and 26 years old, resided in the United States, had access to a smartphone, tablet, or computer device, had normal or corrected-to-normal vision, were able to use a computer or touch screen normally or with reasonable accommodations, and could read and understand English well. Eligibility did not require prior LLM use because the study was designed to compare participants who did and did not report using LLMs.

Next, eligible participants read and gave digital informed consent before proceeding to the main questionnaire. After completing the survey, participants could follow a link to a separate questionnaire and provide their email address to be entered in a raffle to win one \$5 Amazon gift card. Contact information collected for the raffle was stored separately from the survey responses. The main survey took an average of 12 minutes to complete.

A total of 432 prospective participants began the screening process. The derivation of the final analytic sample of 357 participants is described below and can be seen in Table~\ref{tab:participantflow}.

\subsection{Data Preparation and Analytic Sample}
\label{sec:preprocessing}

We reviewed responses for eligibility, completeness, duplication, and implausible values before conducting the analyses. Records were excluded if a prospective participant: 
\begin{enumerate*}[label=(\arabic*)]
    \item did not satisfy the eligibility criteria (N = 10);
    \item satisfied the eligibility criteria but did not proceed to the main survey (N = 31);
    \item submitted a response that exactly duplicated another submission, including identical extended open-ended responses submitted within a short period (N = 2); or
    \item reported internally inconsistent or implausible values, such as more than 24 hours for a typical session, more than seven days of use per week, or reporting LLM use while providing no information about frequency, duration, platforms, interfaces, or purposes (N = 31).
\end{enumerate*}

We applied the exclusion criteria sequentially in the order listed above, and assigned each record to the first applicable criterion. Thus, the resulting counts are mutually exclusive. However, some records met more than one criterion. 

Separately, we flagged records containing open-ended responses that appeared likely to have been generated or duplicated using an automated system (N = 1). Flagging was based on 
\begin{enumerate*}[label=(\arabic*)] 
    \item unnecessary and unrealistic detail;
    \item responses directly copied from examples given in the question;
    \item common LLM-generated sentence structure or phrases; and/or
    \item duplicate responses submitted in quick succession.
\end{enumerate*} For a record to be flagged as ``likely generated,'' a majority of the researchers (three out of four) had to agree for it to be excluded. 

\begin{table}
    \centering
    \begin{tabular}{lcc}
        \textbf{Stage} & \textbf{Excluded} & \textbf{Remaining}\\
        \hline
         Began screening&  & \textbf{432}\\
         Ineligible& 10 & 422\\
         Did not enter main survey& 31 & 391\\
         Duplicate submission & 2 & 389\\
         Implausible/inconsistent responses& 31 & 358\\
         Flagged as likely automated & 1 & \textbf{357}\\
    \end{tabular}
    \caption{Sequential participant exclusion flow from initial corpus to final analytic sample. Records were excluded sequentially and assigned to the first criterion they met. "Remaining" is the number of records after each stage of exclusion.}
    \label{tab:participantflow}
\end{table}

We have several corpus subsets within our sample. The term \textit{participants} refers to all those who completed the survey (357). Of these participants, 64.7~\% (231/357) reported using LLM and 35.3~\% (126/357) did not. We will refer to these participants as \textit{users} and \textit{non-users}, respectively. Finally, 31.7\% (113/357) of our sample opted into providing a response to the optional open-ended reflection. Individuals in this group are referred to as \textit{respondents}. To clarify, all respondents are participants, but not all respondents are necessarily users.

The mean participant age was 22.95 ($SD = 2.43$). Women comprised 69.47~\% (248/357) of the sample, men 15.69~\% (56/357), non-binary participants 12.89~\% (46/357), and 1.96~\% (7/357) selected ``prefer to self-describe.'' For analyses involving gender, the last two gender groups were combined into a single non-binary/self-described category. While we aggregated these groups to support model estimation, we are not implying that these identities are equivalent. Overall, 52.94~\% (189/357) of participants were currently students and 64.99~\% (232/357) reported being employed. Table~\ref{Demographics} in Appendix~\ref{sec:demo} provides the complete demographic characteristics of the sample. 

\subsection{Measures}
\label{sec:measures}
The survey specifically targeted six domains of information: demographics, LLM-use status, intensity of use, purpose of use, breadth of access, and perceived societal effects of LLMs. Table~\ref{tab:surveyItemsTable} in Appendix~\ref{surveyitems} presents the complete survey items and response options. Below, we define the survey items and derived variables used in the analyses.

\subsubsection{LLM-use status} Participants first indicated whether they used LLMs. Participants who selected ``yes'' completed the questions about intensity, purposes, platforms, and interfaces. Participants who indicated ``no'' skipped these questions. All participants answered the perceived societal effects of LLMs question and the optional open-ended reflection. 

\subsubsection{Intensity of use} Users who reported using LLMs provided three estimates of their typical use: 
\begin{enumerate*}[label=(\arabic*)]
    \item \textit{times per day}: the number of separate LLM sessions on a typical day; 
    \item \textit{days per week}: the number of days in a typical week on which they used an LLM; and
    \item \textit{session duration}: the typical length of a single session, reported in hours and minutes. 
 \end{enumerate*}

We analyzed these items individually and used them to construct a relative intensity index, as described in Section~\ref{sec:intensityindex}.

\subsubsection{Purposes of use} LLM users selected all applicable purposes from 13 response options collectively referred to as \textit{LLM use cases}. The options included academic help, writing, brainstorming, research or fact-checking, planning and organization, decision-making, emotional support, mental-health support, health and wellness, social help, creative exploration, entertainment, and other. Users also estimated the percentage of their overall LLM use attributable to coursework (use attributed to school), and where applicable, to employment (use attributed to work). 

\subsubsection{Breadth of access} Users selected all LLM services or platforms they used and all device-interface combinations through which they accessed LLMs. We calculated two count variables:
\begin{enumerate*}[label=(\arabic*)]
    \item \textit{Total services used}: the number of selected LLM services or platforms; and
    \item \textit{Total interfaces used}: the number of selected device-interface combinations.
\end{enumerate*}

We use ``services or platforms'' rather than ``models'' because the response options included a mixture of products, services, and model families. Device-interface combinations included options such as computer browser, computer application, phone browser, and phone application.

\subsubsection{Perceived societal impacts of LLMs} Participants responded to the item ``Overall, I believe LLMs \_\_\_ society,'' using a five-point Likert scale, anchored from strongly harm (1) and strongly benefit (5), with neither harm nor benefit as the midpoint. We refer to this measure as the \textit{SI evaluation rating}. Because this was a single item focused specifically on perceived societal effects, we do not interpret it as a comprehensive measure of attitudes toward, trust in, satisfaction with, or perceived personal usefulness of LLMs. Participants were then invited to respond to the optional open-ended prompt, ``Is there anything else you wish to share with the research team about this topic?'' We refer to this item as the \textit{open-ended reflection}.

\subsection{Quantitative data analysis}
\label{sec:quantitative}
We conducted the quantitative analyses in Stata 19.5 \cite{StataCorp2025} on a Lenovo Slim 7 computer running Windows 11 operating system. We summarized categorical variables using frequencies and percentages. We summarized continuous and ordinal variables using mean, standard deviation, and distribution of participant responses. Because the reported frequency and duration measures were right-skewed, we report medians and interquartile ranges alongside means and standard deviations.

Analyses of LLM-use characteristics were restricted to users who reported using LLMs and provided the required data. Analyses comparing LLM users and non-users used the full analytic sample where data were available. The sample size for each analysis is reported with the corresponding results.

\subsubsection{Relative intensity index}
\label{sec:intensityindex}
We constructed a relative intensity index from times per day, days per week, and session duration to summarize multiple dimensions of reported engagement. Times per day and session duration were right-skewed and were transformed using $\ln(x+0.1)$ before standardization. This natural logarithmic transformation reduced the skew and the influence of extreme values before standardization. We standardized each of the three components within the sample of LLM users and calculated the index as their unweighted mean, as shown in Equation~\ref{eq:zscore}:

\begin{equation}
\label{eq:zscore}
I_i = \frac{z(\ln(\text{T}_i+0.1)) +
z(\text{D}_i) +
z(\ln(\text{S}_i+0.1))}{3}.
\end{equation}

Here, $I_i$ denotes the composite intensity score for user $i$; $\text{T}_i$ is the number of separate LLM sessions user $i$ reported having on a typical day; 
$\text{D}_i$ is the number of days in a typical week that user $i$ reported using LLMs; and 
$\text{S}_i$ is the user's reported typical session duration in hours. 
The function $z(\cdot)$ denotes standardization across participants by subtracting the sample mean and dividing by the sample standard deviation. 
We applied the transformation $\ln(x+0.1)$ to $\text{T}_i$ and $\text{S}_i$ to reduce right skew; adding $0.1$ allowed observations with a value of zero to be retained. 
We divided the sum of the three standardized components by three so that each component contributed equally to the resulting index.
Higher values indicate greater use relative to other LLM users in this sample. We retained the continuous index for inferential analyses, using a two-sample t-test with Cohen's $d$ effect size. For descriptive presentation, we categorized users with scores within 0.5 standard deviations of the sample mean as the middle-intensity group or ``average users.'' Users with scores below or above this range were described as the lower- and higher-intensity groups, respectively. 

\subsubsection{Bivariate analyses}

We used chi-square tests of independence to examine associations between categorical variables, such as demographic groups, selected use cases, device-interface combinations, and services used. We report Cram\'er's $V$ as the effect-size estimate for chi-square tests. To perform post hoc analysis on these results, we used adjusted standardized residuals.

Because continuous use measures were skewed, we used Mann-Whitney $U$ tests to compare two independent groups and Kruskal-Wallis tests to compare more than two independent groups. We calculated $r$ effect sizes for Mann-Whitney tests and ordinal eta-squared ($\eta^2_H$) for Kruskal-Wallis tests \cite{fiel2026effect}. When a Kruskal-Wallis test identified an overall group difference, all post hoc analyses used a Bonferroni correction to reduce the chance of Type 1 errors in our results. 

For all statistical tests, we use $\alpha = 0.05$. We report exact $p$-values when possible and use $p < 0.001$ for smaller values. Because the analyses were exploratory and involved multiple comparisons, we interpret statistically significant results with their effect sizes.

\subsubsection{Exploratory factor analysis and purposes of use}
\label{sec:factoranalysis}
As part of our questionnaire, LLM users were presented with 13 LLM use case items and asked to select all that apply (see Appendix~\ref{sec:llmusechar} Table~\ref{llmusecase}). We conducted an exploratory factor analysis to examine patterns of co-selection among these items. Because the items were binary, we first estimated a tetrachoric correlation matrix. We excluded the ``Other'' response because its low frequency and heterogeneous content did not represent a coherent purpose category. 
We used principal-axis factoring with oblique promax rotation, allowing the factors to correlate. We determined the number of factors to retain by jointly examining the scree plot, eigenvalues, and interpretability of the resulting factor solutions. The scree plot supported a two-factor solution (Figure~\ref{fig:scree} in Appendix~\ref{sec:scree}). Although the second factor had an eigenvalue of 0.98, slightly below the conventional Kaiser criterion, we retained it because the threshold is a heuristic, the value was close to 1, and the factor produced a conceptually coherent and interpretable pattern of loadings. Thus, we retained two factors for subsequent analysis. 

We interpreted absolute factor loadings of at least 0.40 as salient, and retained the item on the factor in which it has the highest loading. Table~\ref{factor} reports all rotated factor loadings. We refer to the resulting factors as exploratory purpose dimensions. Factor analysis identifies patterns of covariance among items and does not identify mutually exclusive types of people, thus we do not interpret these dimensions as user types. We created descriptive purpose dimensions according to whether users selected at least one item associated with the first factor, the second factor, both factors, or neither factor. These groups were informed by the factor structure but were not latent classes or individual factor scores. To understand how individual participant use aligned with each factor, we use Bartlett weighted least squares to produce an unbiased estimate of factor scores \cite{bartlett1937statistical}. This measure illuminates the degree to which a user's choices aligns with each factor, rather than just membership in the purpose dimension group.

\subsubsection{Generalized logistic regression}
\label{sec:regression}

We used a generalized logistic regression to examine associations between LLM-use characteristics and users' SI evaluation ratings. We used Stata's \textit{gologit2} command, which is able to estimate models that are less restrictive than proportional odds models estimated in ordinal logistic regression. This model treats the five response categories as ordered while avoiding the assumption that the distance between adjacent categories is equal. The generalized logistic model allows the coefficients of variables that violate the proportional odds assumption to vary across the logit equations, while constraining the coefficients of variables that satisfy the assumption to remain constant. In \textit{gologit2} this is achieved through the \textit{autofit} function, which begins with an unconstrained model and performs the Wald test on predictors to assess if coefficients differ significantly ($p<0.05$) across categories across the ordinal outcome. 

We estimated a series of nested models to examine how groups of use characteristics contributed to model fit beyond demographic covariates. The baseline model included age, gender, and student status. Subsequent models added:
\begin{enumerate}
    \item \textit{breadth of access}, represented by total services used and total interfaces used;
    \item \textit{intensity of use}, represented by the composite intensity of use index;
    \item \textit{purpose of use}, represented by Bartlett factor scores
    \item all use-characteristic variables together.
\end{enumerate} 

Intensity of use was the only variable found to differ significantly across categories ($p=0.002$) and was unconstrained in models. All other variables were constrained. 

Gender was represented using three indicator variables: men (N = 39), women (N = 172), and non-binary/self-described (N = 20), with men as the reference category. Student status was coded as currently a student (N = 130) or not currently a student (N = 101), with being a student as the reference category. Age was represented as discrete values from 18 to 26. 

Because all variables were measured at the same time, the analyses identify associations between LLM use and SI evaluation ratings but cannot determine causal direction.

\subsection{Qualitative data analysis}
\label{sec:qualitative}

Of the final analytic sample, 113 participants (31.7 \%, 113/357) provided a response to the optional open-ended reflection. The SI evaluation rating recorded the direction and intensity of a judgment but not the reasoning, ambivalence, or context behind it. We analyzed the open-ended reflections to examine the reasoning, concerns, and tensions articulated by respondents who chose to elaborate on their evaluations. Preserving the nuance expressed in these responses was particularly important, as the same reported rating may reflect different underlying concerns. Notably, the open-ended prompt was deliberately unstructured and simply invited further comment, which let us treat what respondents raised as informative rather than as an artifact of how the question was asked.

Thus, we analyzed these responses in two complementary ways. First, we conducted a reflexive thematic analysis to develop an interpretive account of recurring patterns across responses. Reflexive thematic analysis is a widely used approach, where generated themes are constructions developed by the researcher through engagement with the data, rather than categories to be discovered within it \cite{braun2019reflecting}, and the output is interpretive, describing the meaning of patterns rather than how common they are. 

Second, we conducted a descriptive content analysis in which selected thematic codes were operationalized (or quantitized) as binary indicators to describe how frequently a pattern appears across the dataset \cite{sandelowski2009quantitizing}. \citet{sandelowski2001real} argues that counting within qualitative work is a means of documenting and verifying interpretive claims, and \citet{maxwell2010using} similarly notes that descriptive counts allow quantifiers to be stated more precisely. Our first analysis focuses on meaning and relationships among ideas, while the second described how often the operationalized concepts appeared within this self-selected subset.

\subsubsection{Reflexive thematic analysis}

We follow Braun and Clarke's six-phase reflexive thematic analysis framework \cite{braun2006using, braun2019reflecting}. Coding was inductive, generated from the content of responses rather than predetermined criteria. Coding was both semantic and latent, with initial codes staying close to respondents' explicit statements, and theme development interpreting the underlying implicit reasoning or assumptions. 

First, the lead qualitative researcher read and re-read all responses to become familiar with the dataset. Next, they systematically generated initial codes to tag data that was relevant to the research questions. Then, the researcher examined relationships among the codes and related codes were clustered into candidate themes. These candidate themes were subsequently reviewed against the coded responses and the full dataset, with themes added, merged, and refined as needed. After, the resulting themes were named and clearly defined. Finally, the analysis was written. 

The thematic analysis was conducted manually in a document, consistent with \citet{braun2006using}'s position that reflexive thematic analysis does not require specialized software. The full analysis was conducted by a single researcher, with coding decisions and potential themes discussed with the broader research team to sharpen analysis and encourage reflexivity. All co-authors discussed the validity and descriptive value of these themes. At the end of this process, seven themes were produced from the data. 

\subsubsection{Descriptive content analysis}

The thematic analysis was interpretive, describing the meaning of patterns rather than how common they are. To complement such analyses with prevalence descriptions, qualitative researchers use quantitizing, operationalizing thematic codes as binary or numeric indicators to describe
how frequently a pattern appears across a dataset
\cite{sandelowski2001real, sandelowski2009quantitizing}.
Sandelowski argues that counting within qualitative work is a means of documenting and verifying interpretive claims \cite{sandelowski2001real}. Combining the two approaches has recent precedent in research on perceptions of AI \cite{lama2025ai}, and we took a similar approach to capture both the meaning of respondents' views and how widely those views were expressed.

Following development of the thematic interpretation, we created an operational coding framework to characterize the distribution of selected concepts within the 113 open-ended reflections. Each response was coded for the presence or absence of each operationalized subtheme. Responses could be tagged for codes across multiple themes and subthemes; consequently, frequencies do not sum to the number of responses. Coding was managed in Microsoft Excel, with each response as a row and each operationalized subtheme as a binary column. Validation of the codes was performed on 39.8\% (45/113) of the qualitative responses by a secondary researcher. The inter-rater reliability score was calculated with Cohen's Kappa value. The codes and their resulting Kappa values are presented in Appendix~\ref{sec:thematic} as Table~\ref{Tab:ThematicAnalysis}. We interpret Kappa values greater than 0.6 as having moderate agreement, following \citet{landis1977measurement}. 

Responses were also coded descriptively for overall sentiment (e.g., positive, negative, or ambivalent). We applied the ambivalent category only when a respondent directly expressed mixed, conflicting, or difficult-to-reconcile views. Coding for explicit ambivalence highlights responses where respondents identified the complexity that the thematic analysis describes. The resulting quantitized indicators are reported descriptively in Section~\ref{sec:thematicresults}.

\section{Results}
\label{sec:results}
We report the analytic sample size for each analysis because the applicable sample differed according to LLM-use status and item completion. All tests were two-sided and exact $p$-values are reported when possible. Supplementary descriptive results are provided in Appendices~\ref{sec:demo} and \ref{sec:open}--\ref{sec:odds}. 

\subsection{RQ1: Reported intensity, breadth, and purposes of LLM use}
\label{sec:rq1results}

\subsubsection{Prevalence and characteristics of use}
Of the 357 participants, 231 (64.7~\%) reported using LLMs. Among those users, the mean reported frequency was 2.76 sessions per day ($SD=3.2$) on 3.89 days per week ($SD=2.1$). The mean reported duration of a typical session was 1.3 hours ($SD=2.6$). Because these measures were right-skewed, Appendix~\ref{sec:llmusechar} Table~\ref{useChar} also reports their medians (Mdn) and interquartile ranges (IQR). 

    Users reported using a mean of 2.2 LLM services or platforms ($SD=1.6$), accessing them through a mean of 2.2 device-interface combinations ($SD=1.3$), and selecting a mean of 4.4 purposes of use ($SD=2.7$). Appendix~\ref{sec:llmusechar} Tables~\ref{llmusecase}, \ref{llmservice}, \ref{modality}, and \ref{useChar} provide the purposes of use, the services or platforms used, the device-interface combinations used to access, and the frequencies of LLM access,  respectively.

Students comprised 56.3~\% (130/231) of participants who reported using LLMs. Among these students, 94.6~\% (123/130) reported using LLMs for academic purposes, and attributed a mean of 61~\% of their overall LLM use to coursework. Employed participants comprised 64.1~\% (148/231) of LLM users. Among these user, 50.7~\% (75/148) reported using LLMs for work and attributed a mean of 50~\% of their overall LLM use for that purpose.

\subsubsection{Differences by student status}

Students reported using LLMs on more days per week ($Mdn = 4$, $IQR: 2$--$6$) than non-students ($Mdn = 3$, $IQR: 2$--$5$; $z=-2.275$, $p = 0.023$), however that difference was small in magnitude ($r=0.15$). Students also reported longer typical sessions ($Mdn = 0.71$, $IQR: 0.33--1.5$) than non-students ($Mdn = 0.5$, $IQR: 0.25$--$1.08$; ($z=-2.343$, $p=0.019$) with a similarly small magnitude of effect  ($r=0.15$). The difference in sessions per day did not reach the prespecified significance threshold ($z=-1.920$, $p=0.055$, $r=0.13$). 

Students had higher continuous relative intensity of use scores ($Mdn = 0.14$, $IQR: -0.32$--$0.61$) than non-students ($Mdn = -0.3$, $IQR: -0.65$--$0.41$; $t(229) = -2.56$, $p = 0.011$), with a small magnitude of the difference ($d = 0.34$). 

\subsubsection{Differences by gender}

We applied a Bonferroni-corrected significance threshold of $\alpha=0.0167$ to the post hoc pairwise comparisons.

Reported sessions per day differed across gender groups ($H(2)=9.36$, $p = 0.009$),with a small effect ($\eta^2_H = 0.032$). Post hoc pairwise comparisons indicated that men reported significantly more sessions per day ($Mdn = 3$, $IQR: 1$--$6$) than women ($Mdn = 2$, $IQR: 1$--$3$; $p =  0.0019$). No other pairwise comparisons were statistically significant for sessions per day.

The total number of purposes selected also differed significantly across gender ($H(2)=8.46$, $p =  0.015$) with a similarly small effect ($\eta^2_H = 0.028$). Post hoc comparisons indicated that men selected significantly more use cases ($Mdn = 5$, $IQR: 3$--$8$) than women ($Mdn = 4$, $IQR: 2$--$5$; $p = 0.003$). Similarly, the number of LLM services or platforms used differed significantly across gender groups ($H(2)=8.99$, $p = 0.011$, $\eta^2_H = 0.039$), with men reporting using significantly more services or platforms ($Mdn = 2$, $IQR: 1$--$3$) than women ($Mdn = 2$, $IQR: 1$--$2$; $p = 0.005$). Continuous relative intensity of use differed across gender groups ($H(2) = 7.29$, $p = 0.026$), with men reporting more intense use ($Mdn = 0.43$, $IQR: -0.31$--$0.84$) than women ($Mdn = -0.11$, $IQR: -0.58$--$0.44$; $p = 0.004$) with a small effect ($\eta^2_H = 0.023$). 

\subsection{RQ2: Dimensions of purpose and their associations with use}
\label{sec:rq2results}

\subsubsection{Purpose of use factor structure}
A description of the use case variables can be found in Table~\ref{llmusecase}. 
The exploratory factor analysis supported an interpretable two-factor solution (Table~\ref{factor}). Emotional support, mental-health support, entertainment, health and wellness, social help, and creative exploration loaded most strongly on the first factor, which we labeled \textit{personal-oriented use}. Academic help, writing tasks, decision-making, and planning and organization loaded most strongly on the second, which we labeled \textit{task-oriented use}. Decision-making cross-loaded on both factors but was assigned to task-oriented use because its loading was higher on that factor. Brainstorming and research or fact-checking did not meet the prespecified loading threshold of 0.40 on either factor. The two factors accounted for 68.3~\% and 13.7~\% of the total variance, respectively.

\vspace{6pt}
\begin{table}[ht]
\centering
\begin{tabular}{L{4cm} r r}
\toprule
\textbf{Variables} & \textbf{Factor 1} & \textbf{Factor 2} \\
\midrule
Academic help & -0.1490   & \textbf{ 0.4737}  \\
Writing tasks & -0.0151  & \textbf{ 0.4479}  \\
Brainstorming & 0.2851 &  0.1914  \\
Research or fact-checking &  0.0511 &   0.3797  \\
Decision-making &  0.4678  &  \textbf{0.5895}\\
Planning and organization & 0.0906 &  \textbf{0.6991}  \\
Emotional support & \textbf{0.8830}  & 0.0412  \\
Mental health support &  \textbf{0.8688}  &  0.0930  \\
Entertainment &   \textbf{0.7928} &  -0.2711   \\
Health and wellness &   \textbf{0.5026}  &  0.3133\\
Social help & \textbf{0.7122} &  0.2079 \\
Creative exploration & \textbf{0.5934} &   0.1449   \\
Other &  &  \\
\midrule
\multicolumn{3}{l}{\textit{n = 231}} \\
\end{tabular}
\caption{Rotated factor loadings for LLM purpose items (N = 231). Factor 1 is personal-oriented use and Factor 2 is task-oriented use. Loadings with absolute value $\geq 0.40$ (bold) were treated as the threshold.}
\label{factor}
\end{table}

\subsection{Factor scores} 

Nearly half of LLM users 48.1~\% (111/231) selected at least one \textit{task-oriented} and at least one \textit{personal-oriented} use purpose. Task-oriented use alone was also common (40.7~\%, 94/231), whereas personal-oriented use without a task-oriented purpose was relatively uncommon (5.6~\%, 13/231).

While these dimensions help us understand what young adults are using LLMs for, they do not describe the extent to which LLM users engage in task-oriented use and personal-oriented use, respectively. To address this, Bartlett factor scores were computed for both factors. Bartlett factor scores represent a user's relative standing on each factor, where a score near the sample mean indicates an average standing, higher scores indicate above average standing, and lower scores indicate below-average standing. This method is preferable to a tabulation of use cases endorsed within each factor due to the imbalance in the number of use cases that make up each factor (task oriented use is comprised of four factors while personal oriented use is comprised of six).    

The task-oriented use Bartlett factor score had a mean of 0.17 and a standard deviation of 0.36. The personal-oriented use Bartlett factor score had a mean of 0.59 and a standard deviation of 0.47. A bivariate correlation between the two factor scores revealed a weak positive association ($r = 0.31$, $p < 0.001$), consistent with an oblique factor structure. Users were classified into distinct profiles using their standardized factor scores to evaluate their dominant purpose of use factor ($Z_{TO}, Z_{PO}$).  
Users were categorized into one of three profiles: (1) Higher personal-oriented use ($Z_{PO} - Z_{TO} > 0.5$) indicating standing on personal-oriented use that meaningfully exceeds task-oriented use; (2) Higher task-oriented use ($Z_{TO} - Z_{PO} > 0.50$ ) indicating standing on task-oriented use that meaningfully exceeds personal-oriented use; and (3) Comparable use ($|Z_{PO} - Z_{TO}| \leq 0.5$) indicating no meaningful difference between standings on personal and task-oriented use. A standard deviation of 0.50 was used for categorization to reflect a Cohen's d measure of medium effect. Profile membership was determined by the difference between standardized Bartlett scores, and thus, reflects the relative balance of personal and task-oriented use rather than the overall magnitude of alignment with either factor. The category distributions are presented in Table~\ref{tab:profiles}. 

\begin{table}
    \begin{tabular}{ccc}
    \toprule
      Profile of use   & Frequency & Percent\\
      \midrule
      Higher personal-oriented use   & 57 & 24.68\\
      Higher task-oriented use   & 67 & 29.00\\
      Comparable use   & 107  & 46.32\\
      \midrule
    \end{tabular}
    \caption{User profiles of purpose of use (N=231). Profiles are assigned from standardized factor scores. A profile is "higher" when one dimension exceeds the other by >0.50 SD.}
    \label{tab:profiles}
\end{table}

Intensity of use (the composite score created previously) varied significantly by profiles of use ($H(2) = 17.762$, $p <0.001$), with a medium effect ($\eta^2_H = 0.0691$). Post hoc analysis was conducted with an $\alpha = 0.0167$. Higher personal-oriented users had significantly more intense use than higher task-oriented users ($p=0.008$) and comparable use users ($ p< 0.001$).

The total number of LLM platforms/services that users reported using varied significantly by profiles of use ($H(2) =  27.711$, $p <0.001$), with a medium effect size ($\eta^2_H = 0.1128$). Post hoc analysis was conducted with an $\alpha = 0.0167$. Higher personal-oriented users used significantly more platforms/services than higher task-oriented and comparable use users (both $ p < 0.001$). 

The total number of device/interface combinations that users reported using varied significantly by profiles of use ($H(2) = 17.888$, $p <0.001$), with a medium effect ($\eta^2_H =  0.0697$). Post hoc analysis was conducted with an $\alpha = 0.0167$. Higher personal-oriented users used significantly more device/interface combinations than comparable use users ($p<0.001$), as did higher task-oriented users ($p=0.006$). 

\subsection{RQ3: Evaluations of LLMs' societal impacts}
\label{sec:rq3results}
\subsubsection{Quantitative evaluations}

 LLM users reported significantly more favorable evaluations of LLMs' effects on society than non-users ($z = -8.087$, $p < 0.001$), with a moderate effect ($r = 0.43$). Table~\ref{attitudes} presents the complete distribution of responses for both groups.

\vspace{6pt}
\begin{longtable}{L{5cm} r r }
\toprule
\textbf{Items}& \textbf{LLM Users (\%)}  & \textbf{Non-LLM Users (\%)} \\
\midrule
\endfirsthead
\toprule
\textbf{Items} & \textbf{LLM Users (\%)}  & \textbf{Non-LLM Users (\%)} \\
\midrule
\endhead
Strongly harm     & 10.38 & 49.21 \\
Somewhat harm   & 34.63 & 26.98 \\
Neither harm nor benefit   & 7.79 & 11.91\\
Somewhat benefit  & 30.74 & 7.94\\ 
Strongly benefit  & 16.45 & 3.96\\
\midrule
\multicolumn{3}{l}{\textit{}} \\
\caption{Distribution of SI evaluation ratings by LLM-use status show LLM users reported more positive evaluations than non-LLM users. Responses to "Overall, I believe LLMs \_\_\_ society." Cells show percentages within each LLM-use group (users: N = 231; non-users: N = 126)} \\
\footnote{Non-LLM Users: n = 126, LLM Users: n = 231}
\label{attitudes}
\end{longtable}

SI evaluation ratings differed significantly across gender ($H(2)=19.45$, $p < 0.001$), with a small effect ($\eta^2_H =  0.049$). We applied a Bonferroni-corrected significance threshold of $\alpha=0.0167$ to the post hoc pairwise comparisons, which revealed men reported significantly more positive evaluations than women ($p = 0.003$) and participants in the combined non-binary/self describe category ($p < 0.001$).   

Among students, SI evaluation ratings also differed significantly across areas of study ($H(4)=23.79$, $p < 0.001$), with a moderate effect ($\eta^2_H = 0.1144$). We applied a Bonferroni-corrected significance threshold of $\alpha=0.0025$ to the post hoc pairwise comparisons, which revealed STEM students reported significantly more positive evaluations than humanities and arts students ($p =  0.001$) and social science students ($p = 0.002$). Additionally, health students reported significantly more favorable evaluations than humanities and arts students ($p = 0.001$), as did students in professional and applied fields ($p = 0.001$). 

SI evaluations varied significantly by profile of use ($H(2)= 14.840$, $p < 0.001$), with a small effect ($\eta^2_H = .0563$). Post hoc analysis was conducted with an $\alpha$ = $0.0167$. Higher personal-oriented users reported more favorable SI evaluation ratings than those with comparable task-oriented and personal-oriented use ($p< 0.001$). 

\subsubsection{Considerations underlying respondents' evaluations}
\label{sec:thematicresults}

\begin{table}[htbp]
\centering
\small
\begin{tabular}{lrrr}
\toprule
Sentiment & LLM users & Non-users & Total \\
 & ($n = 78$) & ($n = 35$) & ($n = 113$) \\
\midrule
\multicolumn{4}{l}{\textit{Composition (mutually exclusive)}} \\
\addlinespace
Positive content only & 25 (32.1\%) & 2 (5.7\%) & 27 (23.9\%) \\
Negative content only & 17 (21.8\%) & 27 (77.1\%) & 44 (38.9\%) \\
Both positive and negative & 35 (44.9\%) & 5 (14.3\%) & 40 (35.4\%) \\
Neither & 1 (1.3\%) & 1 (2.9\%) & 2 (1.8\%) \\
\midrule
\multicolumn{4}{l}{\textit{Presence of each code (overlapping)}} \\
\addlinespace
Any positive content & 60 (76.9\%) & 7 (20.0\%) & 67 (59.3\%) \\
Any negative content & 52 (66.7\%) & 32 (91.4\%) & 84 (74.3\%) \\
Explicit ambivalence & 7 (9.0\%) & 0 (0.0\%) & 7 (6.2\%) \\
\bottomrule
\end{tabular}
\caption{Sentiment of open-ended reflections by LLM-use status (N=113). Composition rows are mutually exclusive. Presence rows mark whether each code appeared, so they overlap. Cells are n (\%) of each column.}
\label{tab:sentiment}
\end{table}

Of the 357 participants in the analytic sample, 113 (31.7 \%) completed the optional open-ended reflection. To assess how this self-selected subset compared with the participants who did not elaborate, we tested for differences across demographic characteristics and LLM-use status. The two groups were closely matched on LLM-use status ($\chi^2(1) = 1.35$, $p = 0.245$, $\phi = 0.062$), gender ($\chi^2(2) = 3.30$, $p = 0.192$, $V = 0.096$), student status ($\chi^2(2) = 0.04$, $p = 0.851$, $V = 0.010$), education ($\chi^2(3) = 0.60$, $p = 0.895$, $V = 0.041$), and age ($F(8, 348) = 0.90$, $p = 0.518$). Employment status showed a significant overall association ($\chi^2(3) = 8.75$, $p = 0.033$), with a small effect ($V = 0.157$), but no pairwise comparison survived Bonferroni correction ($\alpha = 0.0125$, $|z| \geq 2.50$) and one cell had an expected frequency below five. Thus, respondents who elaborated resemble the full sample on the characteristics we measured, and the concerns reported below are unlikely to represent a demographically different subgroup. Table~\ref{tab:reflectionsubset} in Appendix~\ref{sec:open} reports these comparisons.

That respondents raised these concerns at all is itself a result. The prompt invited any further comment and stated nothing about society, yet a substantial portion of respondents chose to discuss LLMs' broader societal effects, from environmental cost to institutional power, rather than or alongside of, their personal experience. The prominence of societal-scale impact in responses to a neutral prompt suggests that the effects of LLMs on society were close enough to mind to surface unprompted. For this reason, we situate the reflections alongside the SI evaluation rating.

Table~\ref{tab:sentiment} reports the sentiment composition of these reflections. Negative content was present in 74.3 \% (84/113) of responses and positive content in 59.3 \% (67/113), and these categories substantially overlapped, with 35.4 \% (40/113) of reflections containing both. Composition differed by use status. Among LLM users, the most common pattern was a response containing both positive and negative content (44.9 \%, 35/78), followed by positive content only (32.1 \%, 25/78). Among non-users, 77.1 \% (27/35) of reflections contained negative content only and just two responses contained solely positive content. All seven reflections coded for explicit ambivalence came from LLM users.

Thematic analysis of these responses produced seven themes. Across the seven themes, respondents frequently held positive and negative opinions at once. They reasoned about harm at different scales, from their own practices and cognitive habits to educational settings, environmental cost, and the institutions that build and deploy these systems. Counts from the descriptive content analysis indicate the number of responses coded for at least one subtheme within a theme. Percentages describe the distribution of concerns within this self-selected subset rather than the full sample. Table~\ref{Tab:ThematicAnalysis} in Appendix~\ref{sec:thematic} summarizes the themes, descriptive counts, and subcodes. Subcodes were validated by an additional author, with a mean Cohen's Kappa value of 0.78. Only 2/25 subcodes fell under the 0.6 threshold of moderate agreement.

\paragraph{Acceptable use was negotiated between assistance and substitution (21/113, 18.58~\%)}

Many respondents did not have binary acceptance or rejection of LLMs. Many actively constructed and policed a boundary between using LLMs to supplement their own thinking and allowing these systems to substitute for human judgment, effort, or expertise. These boundaries appeared in positive and negative reflections, pointing to a shared ideal of evaluating use. The boundary was more clearly described when discussing high-stakes domains. Several identified mental-health support, medical advice, and academic output as contexts in which substitution was especially concerning. One respondent noted that they ``do not believe AI sites should be used for mental health purposes'' (P102) while another set the boundary at capability, explaining that AI ``is only beneficial if you are capable of doing the work yourself but need a little assistance'' (P369). The differences among these accounts indicate that respondents did not share a single standard for acceptable use. Instead, they negotiated boundaries according to the task, perceived stakes, and amount of human involvement.

\paragraph{Respondents connected overreliance with cognitive harm and epistemic risks (36/113, 31.86~\%)}

A key concern across respondents was that relying heavily on LLMs could weaken independent thinking and make users less likely to evaluate generated information critically. These concerns were often connected: reduced practice in reasoning or verification was perceived as making users more vulnerable to plausible but inaccurate output. One respondent attributed increasing complacency to people who ``rely on it to do their jobs without fact checking'' (P421). Another also broadened this concern to a societal level: ``I worry for the problem solving and thinking abilities of society'' (P173). Respondents also identified limited AI literacy as a possible compounding factor to misplaced trust, noting that many users treat generated responses as authoritative without understanding how LLMs produce them. 

\paragraph{Educational concerns encompassed learning, assessment, and development (13/113, 11.50~\%)}

Respondents working or studying in educational environments described many concerns about students using LLMs to bypass parts of the learning process. Many respondents pulled from direct experience rather than mere speculation. These users perceived possible consequences for the development of fundamental writing, reasoning, research, and emotional communication skills. One high school teacher observed that students’ use is ``very damaging to their learning process and thinking abilities'' and noted it is ``causing a lack of ability to communicate emotions on their own'' (P318). A college professor reported similar concerns with ``independent and free thinking'' among students (P227). Others positioned the harm less in the students than in the conditions of school, with one educator describing LLMs as ''often utilized as a shortcut to a grade'' (P188), addressing the way that learning is assessed. Some respondents considered these risks especially important for younger users who are still forming academic and cognitive habits. These accounts show that some educators and students perceive educational consequences within only a few years of mainstream AI adoption.

\paragraph{Environmental costs operated as a moral tipping point for some respondents (29/113, 25.66~\%)}

Environmental harm was one of the most frequently coded concerns in the dataset, and one of the few that respondents framed in a moral sense as opposed to a more practical one. While most of the harms were weighed against benefits, environmental cost was cited as a reason to withdraw from LLM use altogether. Respondents referenced water consumption, energy use, and the effects of data-center infrastructure. Some framed these concerns in explicitly moral terms. One wrote that ``LLMs and their data centers are killing the planet,'' (P149) while another described environmental effects as ``horrendous and [that they] disproportionately harm minorities'' (P413). The latter connects environmental harm to environmental injustice, highlighting costs of infrastructure in the context of existing patterns of inequality. Several respondents reported actively reducing their LLM use after learning about these environmental costs. Within these accounts, environmental concerns sometimes operated as a reason to limit or reject use rather than as one disadvantage to weigh against potential benefits.

\paragraph{Respondents connected LLM development with concentrated power and limited accountability (11/113, 9.73~\%)}

A subset of respondents shifted attention from individual use to the institutions that develop and deploy LLMs. These responses questioned who controls these systems, who benefits financially, whose work is used in training, and who bears the resulting cost. Training data, in particular, was identified as a vehicle of exploitation. One respondent characterized the use of creative work in training data as ``blatant plagiarism'' (P106). Another respondent connected limited regulation with corporate incentives and broader inequalities saying things like ``we’ve given up on pretty much any reasonable kind of regulation that would remove the profit motive,'' and that LLMs ``supercharge capitalism'' (P213) in ways that benefit the powerful while harming others. These critiques highlight that structural inequality and lack of accountability over a technology can have significant social consequences beyond problems of individual misuse.

\paragraph{Structural conditions made opting out difficult for some respondents (4/113, 3.54~\%)}

Four respondents described using or encountering LLM use as a practical necessity rather than a choice. \textit{This concept of forced participation is distinct from ambivalence.} The concern is that when opting out of LLMs is a cost, individual moral responsibility for use becomes more difficult to place. One respondent described using LLMs despite being morally opposed because they are ``one of the only ways to have certain academic concepts explained to me that’s not behind a paywall'' (P104). Another noted that they are ``integrated into everything in a way that is both useless and actively annoying'' (P46). A third expressed frustration at being unable to avoid an AI-generated overview when using Google Search. Although this theme occurred infrequently, these responses demonstrate that use does not always indicate endorsement. Access barriers, professional expectations, and the integration of LLMs into existing platforms can constrain whether an individual can meaningfully opt out.

\paragraph{Respondents expressed moral positioning through descriptions of their own usage (36/113, 31.86~\%)}

Respondents frequently described what kind of LLM user they believed themselves to be. This was a consistent feature of the data, which also appeared in ambivalent responses. A common theme was differentiation, where respondents distanced themselves from uses they considered harmful or irresponsible. Statements such as ``I don’t copy and paste from ChatGPT'' (P98) and ``Everything AI does for me, I could do by myself. I don't need it'' (P322) communicated reported behavior and moral evaluations. Other respondents acknowledged unresolved tensions in their own practices. One wrote, ``I think there are healthy and unhealthy ways to use it, and I probably fall into both categories'' (P192). This self-awareness in conjunction with continued use suggests that moral self-positioning may be a way of negotiating discomfort about participating in a technology that also raises ethical concerns. 

\begin{figure}[h!]
    \centering     \includegraphics[width=.9\linewidth]{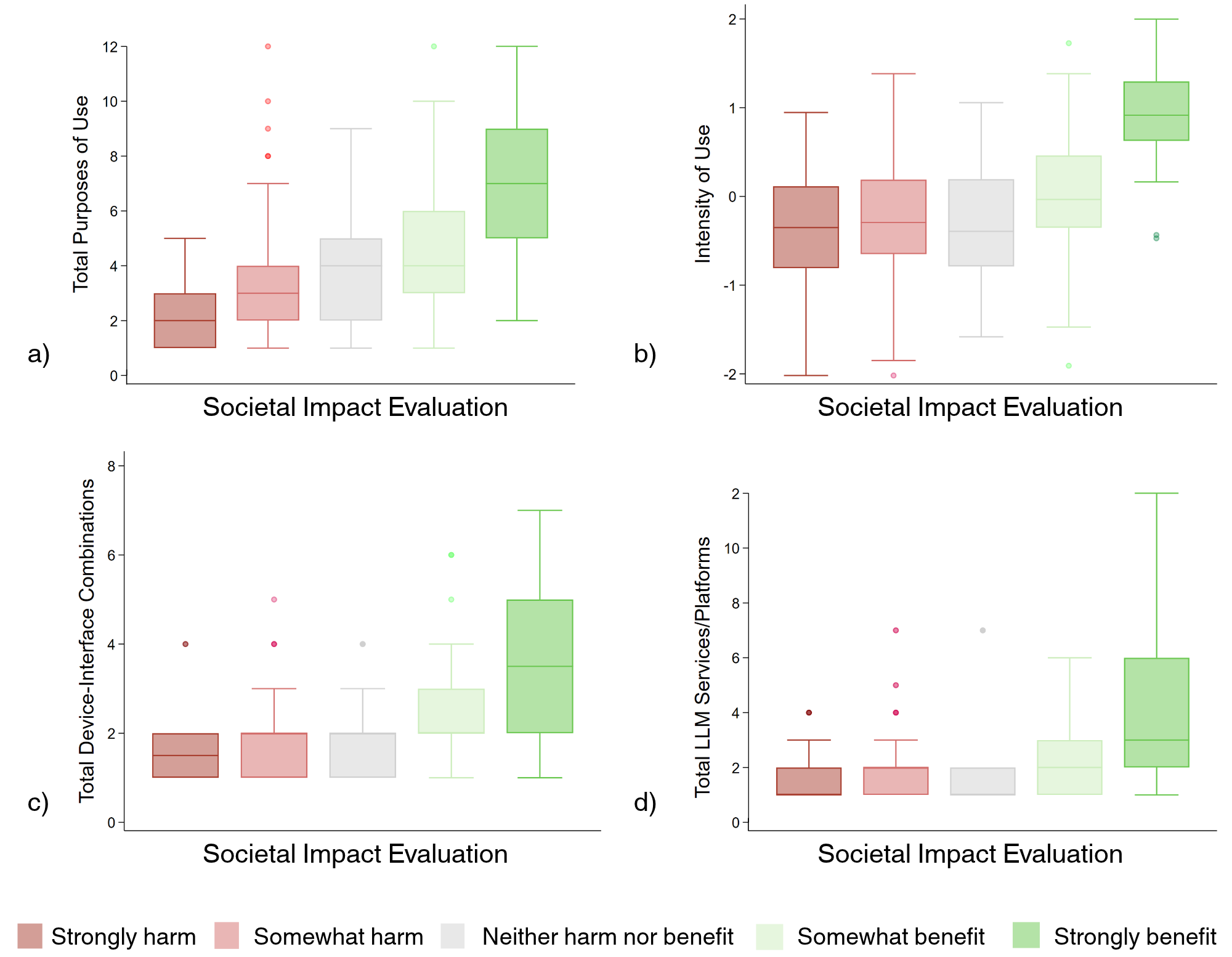}
        \captionsetup{font=small}
        \caption{Use characteristics by SI evaluation rating among LLM users (N = 231). Panels: (a) total purposes of use selected, (b) intensity of use, (c) total device-interface combinations selected, (d) total services/platforms used. Colors show the rating: strongly harm (N = 24), somewhat harm (N = 80), neither (N = 18), somewhat benefit (N = 71), strongly benefit (N = 38). Boxes show the interquartile range with the median as the center line.}
        \label{fig:attitude6}
\end{figure}

\subsection{RQ4: Associations between use characteristics and societal impact evaluations}
\label{sec:rq4results}

Figure~\ref{fig:attitude6} shows each use characteristic by SI evaluation rating. Before estimating the generalized logistic regression models, we examined correlations among the predictors. 

Device/interface combinations and intensity of use were moderately correlated ($r = 0.5$, $p < 0.001$). Additionally, LLM services/platforms used and device/interface combinations were moderately to strongly correlated ($r = 0.68$, $p < 0.001$). Thus, the variables were grouped and added to the regression models jointly. 

The complete correlation matrix is provided in Appendix~\ref{sec:pearson} as Table~\ref{tab:pearsoncorrelation}. 

Tables~\ref{tab:model1}, \ref{tab:model2}, \ref{tab:model3}, \ref{tab:model4}, \ref{tab:model5}, and \ref{tab:model6} (all found in Appendix~\ref{sec:regressionModels}) present the generalized logistic regression models examining associations between participants' use characteristics and their SI evaluation ratings. Odds ratios are reported in Appendix~\ref{sec:odds} Figure~\ref{fig:oddsratios_grid} to facilitate interpretation of the magnitude of each association. To compare between models in our nested design, Table~\ref{table:LRTest} in Appendix~\ref{sec:likelihood} presents the Likelihood Ratio Test. 

The demographic baseline model (Model 1) was statistically significant relative to the intercept-only model ($LR\,\chi^2(4)= 28.06$, $p < 0.001$). Women had lower odds of selecting a more favorable SI evaluation rating than men (OR $= 0.19$, $95\%$ CI: $[0.01, 0.38]$, $p < 0.001$), as did participants in the combined non-binary/self-describe category (OR $= 0.25$, $95\%$ CI $[0.096, 0.64]$, $p = 0.004$). Age was positively associated with the evaluation in the baseline model.

Adding total LLM services/platforms and total device/interface combinations to the demographic covariates  (Model 2) improved model fit relative to the baseline model ($\Delta LR\,\chi^2(2)= 48.61$, $p< 0.001$). In this model, a greater number of total LLM services/platforms used was associated with higher odds of a positive SI evaluation rating (OR $= 1.38$, $95\%$ CI $[1.08, 1.77]$, $ p = 0.01$), as was a greater number of device/interface combinations used (OR $= 1.64$, $95\%$ CI $[1.25, 2.17]$, $p < 0.001$).

Adding the composite intensity index to the demographic baseline (Model 3) also improved model fit ($\Delta LR\,\chi^2(4)= 69.89$, $p< 0.001$). Intensity varied across SI evaluation ratings and is thus unconstrained in this model. Odds of holding a more favorable SI evaluation rating increased progressively across the scale. 
 
Adding the breadth and intensity measures to the demographic covariates simultaneously (Model 4) also improved fit relative to the baseline model ($\Delta LR\,\chi^2(6) = 81.11 $, $p< 0.001 $). In this model, total LLM services/platforms and device/interface combinations were no longer significant. 

A separate model adding factor scores to the demographic baseline (Model 5) improved fit ($\Delta LR\,\chi^2(2)= 55.20 $, $p< 0.001 $). High personal-oriented use scores were associated with higher odds of selecting a move favorable SI evaluation rating (OR = $11.72$, $95\%$ CI $[5.24, 26.19]$, $ p < 0.001 $), as was high task-oriented use scores(OR = $2.25$, $95\%$ CI $[1.30, 3.89]$, $ p = 0.004 $)). 

In the fully adjusted model (Model 6), women and participants in the combined non-binary/self-describe category continued to have lower odds of selecting a more favorable rating than men. Task-oriented, personal-oriented, and intensity of use remained positively associated with SI evaluation rating, whereas LLM services/platforms used and device/interface combinations were not statistically significant after adjustment for the other variables. High personal-oriented use factor scores were more positively associated with favorable SI evaluation ratings than high task-oriented use factor scores.

To better understand how specific LLM characteristics relate to SI evaluation rating, we conducted further likelihood ratio testing. Adding intensity of use to a model specified for breadth of use (Model 2 vs. Model 4) significantly improved model fit ($\Delta LR\,\chi^2(4) = 32.50$, $p < 0.001$). Similarly, adding breadth of use to a model specified for intensity of use (Model 3 vs. Model 4)  improved fit, though with a smaller improvement in $\chi^2$ relative to its degrees of freedom ($\Delta LR\,\chi^2(2) = 11.22$, $p =  0.004$). Adding purpose dimensions to a model specified for breadth and intensity (Model 4 vs Model 6) significantly improved model fit ($\Delta LR\,\chi^2(2) = 10.60$, $p = 0.005$). Finally, adding breadth and intensity to a model specified for purpose of use (Model 5 vs Model 6) significantly improved fit ($\Delta LR\,\chi^2(6) = 36.51$, $p < 0.001$).

To test for multicollinearity in our nested model, we calculated the variance inflation factor (VIF), presented in Appendix~\ref{sec:VIF} as Table~\ref{VIFTable}. All variables included in the nested model had low inflation factors, with a total mean VIF of $1.65$.  
\section{Discussion}
\label{sec:discussion}

\subsection{LLM engagement is multidimensional}

Young adults reported frequent, brief, and multi-purpose engagement with LLMs rather than specialized use. A typical LLM user used LLMs twice a day, on four days of a typical week, for about half an hour at a time. This describes use that is worked into a routine rather than use that takes up long blocks of time. However, averages disguise a wider range. The mean session lasted 1.31 hours, more than twice the median of 0.5 hours, indicating that a small group of users reported much longer sessions. Reporting solely the mean would suggest that a typical session lasts over an hour, which was not the case for most users. 

Use was also spread across services, interfaces, and purposes rather than concentrated in one of each. Users reported a median of two services and two device-interface combinations, so at least half used more than one way of reaching an LLM even though ChatGPT and computer browser access were nearly universal. Users also selected a median of four purposes out of 12. Academic help, writing tasks, brainstorming, and research or fact-checking were reported by more than half of users. Therefore, most users were engaging LLMs for several purposes, not just one. Additionally, students attributed a mean of 61\% of their use to academics, and among the employed users who reported LLM use for work, a mean of 50\% was attributed to work. In both cases, it is clear that a substantial portion of reported use falls outside of those settings.

\subsection{Use and societal impact evaluation are not universal}
\label{sec:notuniversal}

Adoption and use characteristics were not evenly distributed across the sample, and neither were evaluations of LLMs' societal effects. Both distributions differed along the same demographic lines, which suggests use and SI evaluation are related.

\subsubsection{Student status}

Students reported higher intensity of LLM use, using LLMs on more days per week and for longer typical sessions than non-students, although the effect was small. This difference is unsurprising given that 95 \% (123/130) of student users reported academic use and attributed a mean of 61 \% of their overall use to coursework. However, it is worth noting that student status was not associated with purpose dimension. Students used LLMs more heavily than non-students, but being a student did not mean using LLMs solely for academic work.

\subsubsection{Gender}
Across LLM use measures, men reported higher intensity and breadth of use. This finding extends previous literature that shows men as more rapid adopters of new technology, such as the internet \cite{shaouf2018impact}. It also reflects other early analysis on gender differences in AI adoption, especially in professional contexts \cite{cranney2026global}. Gender was also associated with what users used LLMs for. Men were more frequently classified in the task-and-personal group, and women in the task-oriented only group. These findings may point towards a possible gender gap in AI adoption; however, men were underrepresented in our sample (15.69\%, 56/357) and thus these results should be interpreted with caution.

\subsubsection{Societal impact evaluation}
SI evaluation ratings differed across the same groups. Men reported significantly more favorable SI evaluation ratings than women and non-binary/self-described participants, and this difference was not accounted for by their higher reported use, as gender remained the largest demographic coefficient in the fully adjusted model. The difference also appeared in the open-ended reflections, where negative content was expressed less often by men than by women and non-binary individuals. Thus, it arises in both the closed and open-ended measures.

Among students, evaluations also differed by area of study. STEM students reported significantly more favorable SI evaluation ratings than humanities and arts students and social science students, and health students and students in professional and applied fields reported more favorable SI evaluation ratings than humanities and arts students. Because fields of study are themselves often gendered, area of study and gender are not independent explanations, and our sample cannot separate them; part of what we observe as a gender difference may reflect exposure to different domains and professional expectation rather than gender itself, and separating the two requires further testing. Men comprised 15.7 \% (56/357) of the sample and 39 of the LLM users, so gender comparisons rely on a small subgroup, and we identify replication as a priority. The mechanisms underlying these differences remain an open question.

\subsection{Use and societal impact evaluation are related but distinct}
\label{sec:useapproval}

LLM use and SI evaluation are associated with each other, but are not equivalent. Users who used LLMs for more purposes, more often, and for longer sessions had a higher likelihood of rating LLMs as benefiting society. Simultaneously, 45.0 \% (104/231) of LLM users rated these systems as harming society (Table ~\ref{attitudes}.

The same pattern appears within the qualitative data. Nearly half of LLM users who elaborated in the open-ended reflection expressed both positive and negative content in a single reflection (44.9\%, 35/78; Table~\ref{tab:sentiment}), while non-users' reflections were overwhelmingly negative. Co-occurrence of positive and negative content was characteristic of LLM users specifically.

These results operate on different levels. The association of high intensity users and favorable evaluation is a between-person pattern. The dissociation that many individual users engaged extensively and evaluated LLMs critically is within-person, as individual users often held both positive and negative views. These are not contradictory findings, but treating the former as evidence that greater engagement produces a more favorable evaluation of the technology complicates the latter finding. A single rating cannot show that a participant held both views at once. It records only the balance that a participant settled on. Sections~\ref{sec:harmscales} through \ref{sec:measurement} describe those criticisms.

Our design cannot determine which explanation accounts for this association. Use may be associated with evaluation, if repeated useful interactions across many different purposes lead to more favorable assessments of the technology overall. Alternatively, evaluation may be associated with use, if people who view LLMs as beneficial adopt them for more purposes while people who view them as harmful limit or avoid them. A third possibility is that the association partly reflects how we measured it, since participants reported both their use and evaluations in the same survey, which is further elaborated in Section~\ref{sec:measurement}.

We specified our regression models with the SI evaluation rating as the outcome, treating use characteristics as predictors. This choice is based in theory, as research on reinforcement in problematic technology use assumes that direction, with repeated engagement shaping how a person evaluates a technology. Cross-sectional data cannot establish direction. We, therefore, do not reject a second explanation, where prior evaluation shapes use.

Non-users are highly relevant here. They held the most unfavorable position of any group, both in their SI evaluation rating and in their open-ended reflections. If experience produced more favorable evaluation, we would expect non-users to cluster near the midpoint out of unfamiliarity and lack of experience rather than at the unfavorable end of the scale. Their position is more consistent with people declining to use a technology they already view unfavorably. It is important to note that not using LLMs is not the same as not encountering them, since participants encounter LLM output through search results and platform features regardless of whether they report using LLMs themselves. Additionally, their evaluations are open to the same interpretation we apply to users in Section~\ref{sec:personalstandards}, where a stated position can justify a practice that is already occurring. We treat this direction as a hypothesis for longitudinal testing, rather than a finding.

What the open-ended reflections do let us examine is how respondents maintained use and disapproval together. Two aspects of their reasoning shed light on this tension. First, the societal harms named were mostly ones their own use did not control. Second, the standards they set for personal use operated at a personal scale of control. 

\subsubsection{Respondents located harm at scales they could not act on}
\label{sec:harmscales}

Respondents' criticisms concentrated on harms that their own use decisions did not control. This helps explain why use and SI evaluation diverge. Reading across the harms respondents described, we observed the differences of scales that these harms operate at, and correspondingly, whether an individual has the power to effect change by moderating their LLM use. Table~\ref{tab:harmScales} organizes five of the seven themes according to this dimension.

\begin{table}[t]
\begin{tabular}{@{}llrl@{}}
    \toprule
    \textbf{Scale of harm} & \textbf{Theme} & \textbf{Responses} & \textbf{Available to individual action} \\
    \midrule
    The self & Overreliance and epistemic risk & 36 (31.9\,\%) & Yes \\
    The classroom & Educational consequences & 13 (11.5\,\%) & Partly \\
    The environment & Environmental cost & 29 (25.7\,\%) & Only through abstaining \\
    The institution & Concentrated power and accountability & 11 \phantom{0}(9.7\,\%) & No \\
    Exit itself & Constrained opting out & \phantom{0}4 \phantom{0}(3.5\,\%) & No \\
    \bottomrule
  \end{tabular}
  \vspace{2pt}
  \caption{Harm-related themes by scale of harm and availability to individual action (N=113). "Responses" is the number of reflections coded under each theme; responses could receive multiple codes. The availability column is the authors' interpretation.}
  \label{tab:harmScales}
\end{table}

The two remaining themes not included in Table~\ref{tab:harmScales} do not describe societal harms. Instead, they describe how respondents positioned their own practice in relation to harms, including where they drew the boundary between assistance and substitution, and what kind of LLM user they positioned themselves as. Both concern conduct rather than consequence, and will be elaborated on in Section~\ref{sec:personalstandards}. 

Concerns about LLMs causing societal harm were raised mainly by LLM users rather than non-users. LLM users made up 69.0 \% (78/113) of the subset that provided reflections, and 61.9 \% (52/84) of the negatively coded responses came from LLM users. Among the users in this subset, the distribution slightly skewed toward higher-intensity and broader-purpose engagement, though this describes who chose to elaborate rather than who raised which concern.  

The distribution of concerns across Table~\ref{tab:harmScales} does not follow the scale of harm. Overreliance, the one harm a person can address by changing how they use these systems, was raised most often. Environmental cost was raised nearly as often, and abstaining from LLMs entirely is the only individual response available. Institutional power and the difficulty of opting out still arose as concerns as well, although less frequently. Concern did not lessen as harm extended beyond individual power. 

These harms also share a similarity: none of them are observable through using an LLM. Water consumption, training-data sources, and market concentration are learned about through news coverage and public discourse rather than through interaction with an LLM. Thus, a participant's rating combines what they have experienced in their own use, and what they had read about the technology. Our models solely include the former, which is one reason the rating reflects more than a participant's use with these systems. Section~\ref{sec:measurement} elaborates on the measurement question this raises.

Educational harm highlights the partial exception, as unlike the other scales, many respondents observed educational effects firsthand. It is marked as partly available to individual action in Table~\ref{tab:harmScales} because educators and students can change their own assignments and study practices, but not the wider conditions of the education system or how anyone else uses these systems. It was also the theme raised most often by respondents describing direct classroom observation rather than general concern, which impacts the amount of weight these accounts carry. Every form of technology used for communication has attracted a narrative of decline, and concerns about cognitive erosion have historically been raised without evidence to support them. We only measured beliefs and not effects, and nothing here establishes that reasoning or verification skills are deteriorating. However, the observational basis of the educational accounts makes them harder to dismiss on those grounds. 

Respondents may name distant harms because those harms are individually unreachable. Alternatively, distant concern may simply be less demanding, since naming corporate power requires no change in one's own behavior while concerns about one's own overreliance does. While these interpretations assign different levels of responsibility on respondents, the harms that this population expresses are not harms that one's own use decisions determine, which is the condition where continued use and expressed disapproval exist together. A smaller number of respondents also described how cost, professional expectations, or platform integration make abstaining from use difficult or impossible in the first place. \textit{Therefore, use cannot be read as endorsement.}

We note that the accuracy of these beliefs is not at issue here. Beliefs shape the way people adopt LLMs, whether they are willing to accurately disclose use, and how they justify said use, regardless of whether the beliefs are correct. 

\subsubsection{Respondents set personal standards}
\label{sec:personalstandards}

The two themes not included in Table~\ref{tab:harmScales} describe conduct rather than consequence, and both operate at the scale of personal control. Acceptable uses were highlighted in 21 responses (21/113, 18.6\%), and 36 (36/113, 31.9\%) described what kind of user the respondent viewed themselves as, making them more common than any single harm coded. These standards also relate to what respondents reported using LLMs for.

Respondents commonly expressed that a line exists between using an LLM to support their own work and using it to replace their judgment, but did not agree on where that line is drawn. Some set it by domain, differentiating certain areas regardless of how the system was used. Others set it by capability, treating use as acceptable when the person is still able to complete the task themselves. These various standards project different personal judgments on the same behavior. No widely shared norm determined acceptable use in the sample. 

Respondents described their own use in a similar way, where they distinguished themselves from users whose behavior they disapproved of, identifying their own use as defensible. The most common form was a conditional claim about when LLM use is beneficial, which sets a standard the respondent themselves would meet. Others acknowledged that their own practice fell on both sides of the standard they had described. These patterns affect how we interpret purpose of use. In the fully adjusted model, the personal-oriented use factor score was more strongly associated with a more favorable SI evaluation rating than the task-oriented use factor. 
 
Reported purposes describe not only what people do with an LLM, but what uses they feel are acceptable. A participant who rules out mental health support or creative work may qualify those uses as crossing their personal distinction between acceptable and unacceptable use. Thus, purpose of use may also reflect how flexible a person's standard is, which would be one explanation for its association with SI evaluation. 

Both themes answer a structural problem with a personal one. Many of the harms respondents identified occur at the infrastructure and institutional levels, while the responses they described are standards for individual conduct. This may be because personal standards are the only response available, or because attending to personal conduct reduces the sense that the other response is needed. As harms are expressed at different societal levels, efforts to address such harms should differ. AI literacy programs and responsible use policies should address potential for LLM harm at the personal and institutional scale, while government regulation and legislation is best for addressing larger societal harms. 

These results point to a moral negotiation some users may experience when engaging with LLMs. Respondents express negative evaluations of LLMs due to a number of reasons that exist at different societal scales. Many of these perceptions depend on personal principles or moral codes. However, many of these users still engage with LLMs. Individuals with negative perceptions of LLMs may feel pressured professionally or academically to adopt them. Alternatively, these people may explore LLM use tentatively and discover major benefits. Reconciling moral disapproval of LLMs with a desire or need to use them may be difficult. The behavior of positioning one's own LLM usage as morally acceptable could be a result of a separation between personal use and the perceived harms perpetuated by LLM use. Thus, positioning one's own use as acceptable may resolve the tension without requiring any change in behavior.

\subsubsection{Usefulness and societal impact evaluation are separate measurements}
\label{sec:measurement}

The prior discussion raises a question about the outcome variable itself. Our survey item asked participants to judge whether LLMs harm or benefit society, and we have treated that judgment as one measure of how this population views these systems. We do not interpret it as a comprehensive measure of attitudes toward, trust in, or satisfaction with LLMs. The scales at which respondents identified harm ranged from their own cognitive habits to data-center infrastructure. A respondent weighing their own study habits and a respondent weighing industry labor practices are answering the same question about different concepts.

The rating encompasses both of these aspects. Use characteristics were among the strongest predictors in our models, which established that a participant's own engagement is reflected in how they answered. The reflections establish what else is reflected in that answer. Environmental cost, training data, and copyright concerns are not observable through personal use, and participants raised them on the five-point scale that other participants used to report their study habits. Thus, a single number records two judgments at once, including one that use informs, and one that it does not. 

These are separate judgments rather than two expressions of one attitude. The concept of perceived personal usefulness surfaced in the open-ended reflections, where respondents described a system as useful to them while judging its broader effects to be harmful. This points to a construct our measures did not fully capture. Perceived personal usefulness answers whether a system serves the person using it, and is dependent on their own experience of it working or failing. SI evaluation answers what the technology is doing at a scale beyond the individual and depends on information that use does not impact. Respondents are able to hold both positions simultaneously without inconsistency, which itself is a finding. The co-occurrence of positive and negative sentiment in single responses, described in Sections~\ref{sec:harmscales} and \ref{sec:personalstandards}, highlights this.

This has implications for how perceptions of LLMs should be measured. An item asking about effects on society obscures the distinction between what a person has experienced with what they have learned about the technology as a whole. Separating measures of perceived personal usefulness from perceived societal and institutional consequences would allow future work to test whether use is associated with each of those components, and to establish whether the divergence between behavior and evaluation we observe here is maintained when the two are asked separately.

\subsection{Personal-oriented use in LLM engagement}
\label{sec:Supportuse}
Personal-oriented use was common in this sample, with over half of LLM users reporting at least one personal-oriented use purpose. Furthermore, 25.1\% (58/231) of LLM users selected mental health support, 17.8\% (41/231) selected emotional support, and 20.8\% (48/231) selected social help. Although common, mental health support was a use respondent often identified as unacceptable in open-ended reflection. The domain most often singled out as unacceptable and high risk is also one many users reported engaging in.

Beyond its safety implications, the prevalence of these use cases is itself worth highlighting. Notably, 33.77 \% (78/231) of users reported using LLMs for emotional support, mental health support, or social help. Given well-documented gaps in access to mental healthcare, this pattern may point to people turning to accessible systems in the absence of other support. We do not interpret this as evidence that LLMs are meeting that need, and the reliability and safety concerns above caution against assuming they do. However, the frequency with which young adults report this use marks an important direction for future research.

\subsubsection{Personal-oriented use rarely occurs alone}

Although common, personal-oriented use rarely occurred on its own, with only 5.6 \% (13/231) of users reporting personal-oriented use purposes in isolation. Instead, two major purpose of use dimensions emerged. Users who used LLMs for only task-oriented purposes made up 40.7\% (94/231) of LLM users, while around 48.1\% (111/231) of users reported use for both task-oriented and personal-oriented use. Within the purpose structure, brainstorming and research or fact-checking, which were two of the four most frequently reported purposes, did not load cleanly on to either factor. The task-oriented and personal-oriented distinction does not account for a substantial part of what LLM users reported doing. We hypothesize the brainstorming use case resisted classification due to its applicability to either task-oriented or personal-oriented use. One person may brainstorm a business idea, while another may brainstorm an idea for a song, or ways to begin a difficult conversation. The research and fact-checking use case may follow a similar logic. 

Decision-making showed the opposite pattern, loading on both dimensions rather than neither. The item did not specify the kind of decision, and decisions arise in both domains, from choosing a course or project approach to deciding how to handle a conflict or a health concern. The dimensions we identified correspond roughly with the instrumental and relational dependencies distinguished by the LLM-D12 scale \cite{yankouskaya2025llm}, although decision-making, which that scale treats as instrumental, loaded on both of ours. While these categories were constructed from attitudinal assessments of participants' relationships with LLMs, this study uses binary behavioral measures to understand what kinds of LLM use cases are empirically grouped together. This empirical evidence supports the theoretical idea proposed in \citet{shi2026stumbling}, that initial use of LLMs for task completion can naturally evolve into emotional support. Our study is cross-sectional and thus cannot speak to the evolution of the purpose of LLM use. What our results add is prevalence: personal-oriented use purposes are reported by a majority of users in a general young-adult sample, not only by users of systems designed for companionship. Those users seek personal-oriented use alongside task use. The absence of a major group of personal-oriented-only users is difficult to reconcile with a theory in which personal-oriented use arises independently of task-oriented use. Therefore, we interpret our findings as consistent with, though not a direct test of, the proposed pathway of LLM use evolution. 

\subsubsection{Higher personal-oriented users engage more intensively and broadly}
Users whose personal-oriented use dominated their task-oriented use had higher intensity and breadth of access when compared to higher task-oriented users and comparable use users. We note that the personal-oriented use factor included six individual use cases, while the task-oriented use factor included four. This fact may affect the accuracy of the Bartlett factor score estimation.  

In our study, higher personal-oriented users used significantly more LLM services than higher task-oriented users. Social media research explores a phenomenon called "platform swinging,'' or the tendency for high intensity users to frequently switch between different social media platforms to meet different needs \cite{wang2024one, tandoc2019platform}. This same behavior may also exist among LLM users, as different LLM services are designed for different use cases and users may frequently switch between them. Access across multiple devices and interfaces also makes a system available in more contexts at a shorter notice. Both patterns describe engagement that enables access across a person's day rather than a specified time or place. 

Breadth was also associated with more favorable SI evaluation ratings on its own, but this association did not remain once intensity and purpose were accounted for. Thus, breadth does not hold information about SI evaluation ratings independent of what people use LLMs for and how much they use them. This is consistent with the social media literature that multi-service and multi-interface access is something that occurs with intensive and multi-purpose engagement.

\subsubsection{Entangled use complicates safety assumptions}

The purposes users reported are not equivalent in what is at stake if a system responds poorly. Mental health support was reported by a quarter of users (58/231, 25.1\%), making it one of the more commonly selected personal-oriented purposes in this sample, and it is also the area where existing work has raised the most specific concerns.

Intense and broad LLM engagement is not inherently harmful; however, users seeking support for mental health concerns may be uniquely susceptible to the harms of sycophantic and agreeable models. Constant agreement and affirmation from a system delivered without professional clinical judgment can have dangerous mental health consequences, reinforcing harmful patterns of thought. In several extreme cases involving LLM users seeking mental health support, documented cases and system evaluations have revealed that LLMs validate dangerous and violent expressions that a professional provider would have likely flagged and addressed \cite{hill2025teen, yeung2025psychogenic, moore2025expressing}.

These risks are heightened when we consider that personal-oriented use in this population is not confined to systems or users dedicated to that purpose, and generally occurs on general-purpose LLMs among people who also use those services for productivity tasks. This may mean task-oriented and personal-oriented use are entangled, occurring on the same LLM services and even within the same conversations. Safety approaches that assume a recognizable mental health context, either through separate platforms or context at the start of a conversation, will not reach conversations that start with a task related use. Given evidence that general-purpose model responses become less reliable in complex or prolonged mental health interactions \cite{arnaiz2026between, badawi2026can, moore2025expressing}, these results raise the question of whether task and personal-oriented use also co-occur within conversations, and how LLMs behave in those contexts. 
 
This study aims to characterize LLM engagement, not its consequences. Neither intensity nor personal-oriented use is evidence of reliance without a measure of effect on mental health, impaired control, or functional consequences. 

\subsection{Limitations} 

This study is cross-sectional. All associations we report are between-person and cannot establish direction, which is most consequential for the relationship between use and SI evaluation. We specify where direction is assumed rather than demonstrated based on existing problematic technology use literature, and we treat the reinforcement processes we describe as hypotheses for longitudinal testing rather than findings.

All measures were self-reported. Estimates of technology use often diverge from true behavior, and our intensity measures asked users to estimate a typical day and week rather than to report a specific interval. Reported purposes indicate what users recognized and were willing to report as a use. We addressed this by measuring engagement across several dimensions rather than relying on a single estimate, so that frequency, duration, breadth, and purpose could be examined together rather than any one carrying the characterization. Because use and evaluation were reported in the same survey, common-method variance may contribute to their association. 

Participation was voluntary so the sample is subject to self-selection. People with strong views about LLMs, in either direction, may have been more likely to respond to a survey on the topic than those without them, which could underrepresent indifference or ambivalence. However, the sample included substantial variation on both dimensions of interest of LLM users and non-users, and evaluations spanned the full scale, with users and non-users distributed across benefit and harm responses. Thus, the comparisons we report explain groups that were both well represented rather than on a narrow range of opinion.

The same concern applies to the qualitative data, which came from 31.7 \% (113/357) of respondents who completed the optional open-ended reflection. This subset of participants may hold more articulated views than those who abstained from responding. However, this subset did not differ significantly from the rest of the sample on LLM-use status, gender, student status, education, or age, so it is not demographically distinct. We present the qualitative findings as an account of how these respondents reasoned rather than as an estimate of how common that reasoning is in the full sample.

Our sample was 69.47\% (248/357) women, 15.69\% (56/357) men, and 14.85\% (53/357) non-binary or self-described participants, indicating an oversampling of women and non-binary/self-described people and an undersampling of men. Gender was associated with both use and SI evaluation rating, but men made up only 39 of the 231 LLM users, so it is important to note that comparisons were made on a small subgroup of participants. We report effect sizes alongside all significance tests so the magnitude of these differences can be assessed independently of the sample size, and we identify replication of the gender findings as a priority for future work.

Finally, participants who did not report using LLMs still encounter LLM output through search results and platform features, so this comparison separates intentional use rather than exposure. Additionally, data were collected between November 2025 and January 2026, and both the services users used and the concerns they raised may date quickly.

\section{Conclusion and Future Work}
\label{sec:conclusion}

LLM use is complex and variable across populations. Thus, it cannot be understood from studying frequency of access alone. This study investigates the roles that session duration, breadth of access, purpose of use, and SI evaluation play in shaping LLM engagement.

Overall, LLM use was associated with more favorable SI evaluation, yet 45 \% of users judged LLMs harmful to society, and nearly half of users who elaborated expressed positive and negative views in the same response. Thus, LLM use does not equate to endorsement of the technology. Many users hold conflicted or negative views of the technology while still maintaining engagement.

Engagement was frequent and multi-purpose rather than specialized. Task-oriented and personal-oriented use purposes emerged as distinct dimensions, however further user
classification revealed personal-oriented use rarely occurred alone. Users with higher personal-oriented LLM use reported higher intensity of use and breadth of access than higher task-oriented users. High personal-oriented use standing was more strongly associated with favorable SI evaluation than high task-oriented use standing. 

This study is not a diagnosis of LLM reliance. It is a snapshot of how a large sample of young adults engaged with LLMs are a particular moment, intended to characterize use rather than to establish impaired control or functional consequences. We combined reported frequency and session duration into an exploratory relative-intensity index to summarize engagement within this sample. Additionally, we related that index to purpose dimensions and SI evaluation ratings. This standardized, multidimensional approach has not previously been applied to young adults' LLM use, and it offers a way to describe engagement beyond just frequency alone. We, therefore, present this work as a preliminary foundation, a baseline characterization, and a measurement approach that longitudinal and LLM reliance-focused studies can build on.

These findings identify several outstanding measurement and design questions. This study directly investigated how participants view LLMs as affecting society. However, open-ended responses identified harms that ranged from personal to societal. Many respondents evaluated perceived personal usefulness and effect of society differently, motivating future studies that investigate different facets of perception and their relationship with overall LLM engagement.

Longitudinal designs that measure LLM use and perception along with impaired control and psychological assessments are needed to understand the relationship between intensive use and harmful reliance. Such work should prioritize in-the-wild behavioral observation, as estimates of typical use may diverge from behavior itself. Without those measures, innocuous intensive use cannot be distinguished from problematic engagement.

\begin{acks}
The authors acknowledge the support from the Case Western Reserve University Expanding Horizons Initiative in the College of Arts and Sciences and the Jack, Joseph and Morton Mandel Foundation through an Experimental Humanities award. Additionally, the first author was supported by a summer research award provided by the CWRU Undergraduate Research Office and the Case Alumni Association. Lastly, the authors would like to thank Kaleb Kim, Hailey Chu, Rachel McClaine, Morgan McLoughlin, and Dr. Kim Emmons. 
\end{acks}

\bibliographystyle{ACM-Reference-Format}
\bibliography{refs}

\appendix
\label{sec:Appendix}
\section{Survey Items Description}
\label{surveyitems}
\begingroup
\renewcommand{\arraystretch}{0.8}
\setstretch{0.9}
\begin{longtable}{L{0.25\textwidth} L{0.2\textwidth} L{0.45\textwidth}}
\toprule
\textbf{Variable} & \textbf{Format} & \textbf{Response options} \\
\midrule
\endfirsthead
\multicolumn{3}{l}{\textit{Table~\thetable\ continued}}\\
\toprule
\textbf{Variable} & \textbf{Format} & \textbf{Response options} \\
\midrule
\endhead
\midrule
\multicolumn{3}{r}{\textit{Continued on next page}}\\
\endfoot
\bottomrule
\endlastfoot

\addlinespace[3pt]
\multicolumn{3}{l}{\textbf{Demographics}} \\
\addlinespace[3pt]
\quad Gender & Single choice & Male; Female; Non-binary; Prefer to self-describe \\
\quad Age & Open-ended & Years (eligibility restricted to 18--26) \\
\quad Education & Single choice &
Ph.D., J.D., or M.D.\newline
Master's degree\newline
Bachelor's degree\newline
Associate degree\newline
Some college credit, no degree\newline
Trade, technical, or vocational training\newline
High school graduate or equivalent\newline
Some high school, no diploma \\
\quad Student status & Single choice & Currently a student; Not currently a student \\
\quad Area of study & Open-ended & Coded post hoc into five fields \\
\quad Employment status & Single choice & Full-time; Part-time; Contract/temporary; Unemployed or unable to work; Full-time student \\
\quad Industry of work & Open-ended & --- \\
\midrule

\addlinespace[3pt]
\multicolumn{3}{l}{\textbf{LLM-use status}} \\
\addlinespace[3pt]
\quad LLM use & Single choice & Yes; No \\
\addlinespace[5pt]\midrule

\addlinespace[3pt]
\multicolumn{3}{l}{\textbf{Intensity of use}} \\
\addlinespace[3pt]
\quad Times per day & Open-ended & Separate sessions on a typical day \\
\quad Days per week & Open-ended & Days in a typical week (0--7) \\
\quad Session duration & Open-ended & Typical length of one session, in hours \\
\midrule

\addlinespace[3pt]
\multicolumn{3}{l}{\textbf{Purpose of use}} \\
\addlinespace[3pt]
\quad LLM use cases & Select all &
Academic help\newline
Writing tasks\newline
Brainstorming\newline
Research or fact-checking\newline
Decision-making\newline
Planning and organization\newline
Emotional support\newline
Mental health support\newline
Entertainment\newline
Health and wellness\newline
Social help\newline
Creative exploration\newline
Other \\
\quad Use attributed to school & Open-ended & 0--100\,\% of overall LLM use \\
\quad Use attributed to work & Open-ended & 0--100\,\% of overall LLM use \\
\midrule

\addlinespace[3pt]
\multicolumn{3}{l}{\textbf{Breadth of access}} \\
\addlinespace[3pt]
\quad Total services used & Select all &
ChatGPT\newline
Claude\newline
Gemini\newline
DeepSeek\newline
Llama\newline
Grok\newline
Perplexity\newline
Replika\newline
Character AI\newline
Mistral AI\newline
Microsoft Copilot\newline
Other \\
\quad Total interfaces used & Select all &
Computer (app)\newline
Computer (browser)\newline
Phone (app)\newline
Phone (browser)\newline
Tablet (app)\newline
Tablet (browser)\newline
Command line interface\newline
Other \\
\midrule

\addlinespace[3pt]
\multicolumn{3}{l}{\textbf{Perceived societal effects of LLMs}} \\
\addlinespace[3pt]
\quad SI evaluation rating & 5-point Likert &
``Overall, I believe LLMs \underline{\hspace{.75cm}} society.''\newline
Strongly harm (1); Somewhat harm (2); Neither harm nor benefit (3); Somewhat benefit (4); Strongly benefit (5) \\
\quad Open-ended reflection & Open-ended, optional &
``Is there anything else you wish to share with the research team?" \\
\midrule
\caption{Survey items and their response options. Intensity, purpose, and breadth items were shown only to participants who reported LLM use.}
\label{tab:surveyItemsTable}\\
\end{longtable}
\endgroup 
\clearpage
\section{Participant Demographics}
\label{sec:demo}
\vspace{4pt}
\begingroup
\renewcommand{\arraystretch}{0.8}
\begin{longtable}{L{10.0cm} r r}
\toprule
\label{Demographics}
\textbf{Items} & \textbf{Frequency} & \textbf{Percent} \\ 
\midrule
\endhead
\textbf{Gender} & & \\
\quad Male   & 56  & 15.69 \\
\quad Female & 248 & 69.47 \\
\quad Non-Binary & 46 & 12.89 \\
\quad Prefer to self-describe & 7 & 1.96 \\
\midrule
\textbf{Age} & & \\
\quad 18 & 17 & 4.76 \\
\quad 19 & 23 & 6.44 \\
\quad 20 & 29 & 8.12 \\
\quad 21 & 37 & 10.36 \\
\quad 22 & 41 & 11.48 \\
\quad 23 & 40 & 11.20 \\
\quad 24 & 36 & 10.08 \\
\quad 25 & 77 & 21.57 \\
\quad 26 & 57 & 15.97 \\
\midrule
\textbf{Education}\\
\quad Ph.D., J.D., M.D., or equivalent & 5 & 1.40 \\
\quad Masters degree & 35 & 9.80 \\
\quad Bachelors degree & 158 & 44.26 \\
\quad Some college credit, no degree & 103 & 28.85\\
\quad Associates degree & 11 & 3.08 \\
\quad Trade, technical, vocational training or apprenticeship & 6 & 1.68 \\
\quad High school graduate (or equivalent, e.g. GED) & 35 & 9.80\\
\quad Some high school, no diploma & 4 & 1.12\\
\midrule
\textbf{Employment}\\
\quad Full time & 138 & 38.66 \\
\quad Part time & 83 & 23.25 \\
\quad Contract and temporary & 11 & 3.08\\
\quad Unemployed or Unable to work & 31 & 8.68\\
\quad Full time student & 94 & 26.33\\
\midrule
\textbf{Student status} & & \\
\quad Currently a student & 189 & 52.94 \\
\textbf{\quad \quad Area of Study} & & \\
\quad\quad\quad STEM & 51 & 26.98 \\
\quad\quad \quad Health & 40 & 21.16 \\
\quad\quad \quad Arts and Humanities & 14 & 7.41 \\
\quad\quad \quad Social Sciences & 52 & 27.51 \\
\quad\quad \quad Professional and Applied Fields & 21 & 11.11 \\
\quad\quad \quad Missing/Prefer not to say & 11 & 5.82 \\
\quad Not currently a student & 168 & 47.06 \\
\midrule
\noindent\textit{n\,=\,\textbf{357}} \\
\caption{Demographic characteristics of the analytic sample (N=357). Percentages use the full sample, except area of study, which uses current students (N=189).} \\
\end{longtable}
\endgroup
\clearpage
\section{LLM Use Characteristics}
\label{sec:llmusechar}
\begin{table}[h]
\centering
\begin{minipage}[t]{0.48\textwidth}
\centering
\begin{tabularx}{\linewidth}{>{\raggedright\arraybackslash}X r r}
\toprule
\textbf{Items} & \textbf{Frequency} & \textbf{Percent} \\
\midrule
Academic help & 160 & 69.26 \\
Writing tasks & 142 & 61.47 \\
Brainstorming & 129 & 55.84 \\
Research or fact-checking & 128 & 55.41 \\
Decision-making & 51 & 22.08 \\
Planning and organization & 97 & 41.99 \\
Emotional support & 41 & 17.75 \\
Mental health support & 58 & 25.11 \\
Entertainment & 31 & 13.42 \\
Health and wellness & 74 & 32.03 \\
Social help & 48 & 20.78 \\
Creative exploration & 34 & 14.72 \\
Other & 11 & 4.76 \\
\bottomrule
\end{tabularx}
\caption{Purposes of LLM use (N=231). Multiple selections were allowed, so percentages do not sum to 100.}
\label{llmusecase}
\end{minipage}
\hfill
\begin{minipage}[t]{0.48\textwidth}
\centering
\begin{tabularx}{\linewidth}{>{\raggedright\arraybackslash}X r r}
\toprule
\textbf{Items} & \textbf{Frequency} & \textbf{Percent} \\
\midrule
ChatGPT & 215 & 93.07 \\
Gemini & 94 & 40.69 \\
Microsoft Copilot & 54 & 23.38 \\
DeepSeek & 32 & 13.85 \\
Claude & 31 & 13.42 \\
Perplexity & 19 & 8.23 \\
Grok & 17 & 7.36 \\
Llama & 11 & 4.76 \\
Character AI & 11 & 4.76 \\
Replika & 2 & 0.87 \\
Mistral AI & 2 & 0.87 \\
Other & 21 & 9.09 \\
\bottomrule
\end{tabularx}
\caption{LLM services or platforms used (N=231). Multiple selections were allowed, so percentages do not sum to 100.}
\label{llmservice}
\end{minipage}
\end{table}

\vspace{-20pt}
\begin{longtable}{L{6.5cm} r r}
\toprule
\textbf{Items} & \textbf{Total} & \textbf{Percent} \\
\midrule
\endfirsthead
\toprule
\textbf{Items} & \textbf{Total} & \textbf{Percent} \\
\midrule
\endhead
Computer (App)        & 47 & 20.35 \\
Computer (Browser)   & 202 & 87.45  \\
Phone (App)        & 113 & 48.92 \\
Phone (Browser)     & 108 & 46.75 \\
Tablet (App) & 21 & 9.09\\
Tablet (Browser) & 18 & 7.79\\
Command line & 4 & 1.73\\
Other & 1 & 0.43\\ 
\midrule
\caption{Device-interface combinations used to access LLMs (N=231). Multiple selections were allowed, so percentages do not sum to 100.}
\label{modality}
\end{longtable}

\vspace{-20pt}
\begin{longtable}{L{5cm} r r r}
\toprule
\textbf{Items} & \textbf{Mean (SD)} & \textbf{Median (IQR)}\\
\midrule
\endfirsthead
Times per Day          & 2.76 (3.16) &  2(1-3)\\
Days per Week (0--7)   & 3.89 (2.09) &  4(2--6)\\
Session Duration (hours)        & 1.31 (2.58) &  0.5(0.25--1.47)\\
Services/Platforms  & 2.20 (1.56) & 2(1-3) \\
Total Interfaces Used & 2.23 (1.26) & 2(1--3)\\
Purposes of Use                 & 4.35 (2.65) & 4(2--6)\\
\midrule
\multicolumn{3}{l}{\textit{n\,=\,231}} \\
\caption{Descriptive statistics for LLM use characteristics (N=231). Session duration is in hours; totals are counts of selected services or platforms, interfaces, and purposes. Medians and IQRs are reported because the measures were right-skewed.}
\label{useChar}
\end{longtable}

\section{Open-Ended Reflection Response Rates}
\label{sec:open}
\begin{table}[htbp]
\centering
\small
\begin{tabular}{llrrr}
\toprule
Characteristic & Level & $n$ & Provided & \% \\
\midrule
\multicolumn{5}{l}{\textit{Full analytic sample} ($n = 357$; overall rate 31.7 \%)} \\
\addlinespace
LLM-use status & User & 231 & 78 & 33.8 \\
 & Non-user & 126 & 35 & 27.8 \\
\addlinespace
Gender & Men & 56 & 19 & 33.9 \\
 & Women & 248 & 72 & 29.0 \\
 & Non-binary/self-described & 53 & 22 & 41.5 \\
\addlinespace
Student status & Currently a student & 189 & 59 & 31.2 \\
 & Not currently a student & 168 & 54 & 32.1 \\
\addlinespace
Employment & Full time & 138 & 45 & 32.6 \\
 & Part time & 83 & 30 & 36.1 \\
 & Contract/temporary & 11 & 7 & 63.6 \\
 & Unemployed or full-time student & 125 & 31 & 24.8 \\
\addlinespace
Education & Graduate degree & 40 & 12 & 30.0 \\
 & Bachelor's degree & 158 & 52 & 32.9 \\
 & Some college & 103 & 30 & 29.1 \\
 & Less than a bachelor's degree & 56 & 19 & 33.9 \\
\midrule
\multicolumn{5}{l}{\textit{LLM users only} ($n = 231$; overall rate 33.8 \%)} \\
\addlinespace
Purpose dimension & Task-oriented only & 94 & 26 & 27.7 \\
 & Task and personal & 111 & 42 & 37.8 \\
 & Personal-oriented only & 13 & 6 & 46.2 \\
 & Neither & 13 & 4 & 30.8 \\
\addlinespace
Relative intensity & Lower & 53 & 16 & 30.2 \\
 & Middle & 117 & 35 & 29.9 \\
 & Higher & 61 & 27 & 44.3 \\
\bottomrule
\end{tabular}
\caption{Open-ended reflection response rates by respondent characteristics. N is the number of respondents in each category; "Provided" and \% are the number and share who wrote a reflection. The upper panel uses the full sample (N=357); the lower panel uses LLM users only (N=231).}
\label{tab:reflectionsubset}
\end{table}

\clearpage
\section{Thematic Analysis Themes and Inter-Rater Reliability}
\label{sec:thematic}
\begingroup
\renewcommand{\arraystretch}{0.8}
\begin{longtable}{L{11cm} r r}
\label{Tab:ThematicAnalysis}
\textbf{Themes} & \textbf{Frequency} & \textbf{Cohen's Kappa}\\
\midrule
\endhead
\textbf{Acceptable use was negotiated between assistance and substitution.} & 21 & \\
\quad Support not replace & 6 & 0.73\\
\quad Acceptable use & 17 & 0.78\\
\quad Unacceptable use & 9 & 0.78\\
\midrule
\textbf{Participants connected overreliance with cognitive and epistemic risks.} & 36 & \\
\quad Critical thinking & 18 & 0.93\\
\quad Skill atrophy & 13 & 1.00\\
\quad Overreliance & 11 & 0.69\\
\quad Misinformation and epistemic risk & 9 & 0.69\\
\quad Low AI literacy & 8 & 0.79\\
\midrule
\textbf{Educational concerns encompassed learning, assessment, and development.} & 13 & \\
\quad Academic integrity & 4 & 1.00\\
\quad Loss of learning & 7 & 0.65\\
\quad Developmental harm & 7 & 1.00\\
\midrule
\textbf{Environmental costs was a moral tipping point for some participants.} & 29 & \\
\quad Environmental concern & 29 & 0.94 \\
\quad Environment as a tipping point & 3 & 0.79\\
\midrule
\textbf{LLM development is connected to concentrated power and limited accountability.} & 11 & \\
\quad Copyright & 6 & 0.66\\
\quad Profit motive & 2& 0.66\\
\quad Calls for regulation & 5 & 1.00\\
\midrule
\textbf{Structural conditions made opting out difficult for some participants.} & 4 & \\
\quad Reluctant use & 2 & 1.00\\
\quad Forced adoption & 2 & 0.66\\
\midrule
\textbf{Participants expressed moral positioning through their own usage.} & 36 & \\
\quad Conditional benefit & 27 & 0.70\\
\quad Benefit varies by purpose of use & 9 & 0.55\\
\quad Future benefit vs. current harm & 3 &  0.65\\
\quad Self as ethical & 8 & 0.63\\
\midrule
\textbf{Sentiment} \\
\quad Positive & 67 & 0.77\\
\quad Negative & 84 & 0.91\\
\quad Ambivalent & 7 & 0.85\\
\midrule
\caption{Themes and subthemes from the thematic analysis, with the number of reflections coded for each (N=113). A theme's count is the number of responses with at least one of its subthemes. Responses could receive multiple codes, so counts do not sum to 113. \textit{Note:} The mean kappa value of subcodes = 0.78.}
\end{longtable}
\endgroup

\newpage
\section{Scree Plot of Eigenvalues from Factor Analysis}
\label{sec:scree}
\begin{figure}[h!]
    \centering
     \includegraphics[width=.7\linewidth, trim={0cm 0cm 0 0cm},clip]{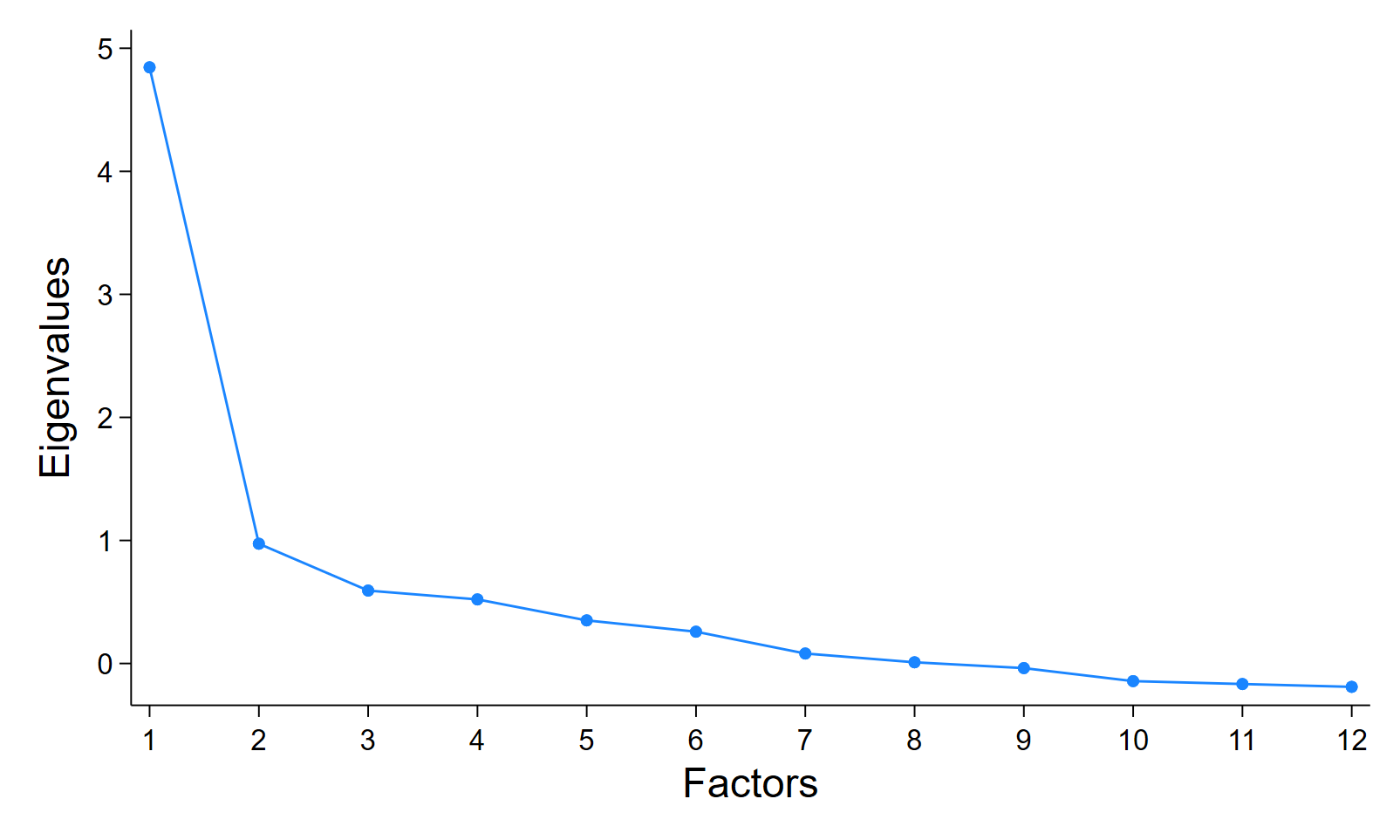}
        \captionsetup{font=small}
        \caption{\centering Scree plot of eigenvalues produced by exploratory factor analysis of 12 LLM purpose items (N=231). The x-axis gives the factor number and y-axis its eigenvalue. The curve elbows after the second factor, whose eigenvalue (0.98) falls just below the conventional Kaiser threshold of 1.0. Two factors were retained.}
        \label{fig:scree}
\end{figure}

\section{Pearson Correlation of Regression Variables}
\label{sec:pearson}
\begin{table}[H]
\centering
\resizebox{\textwidth}{!}{%
\begin{tabular}{l c c c c c c c c c c}
\hline
 & 1. & 2. & 3. & 4. & 5. & 6. & 7. & 8. & 9. & 10. \\
\hline
1. SI Evaluation Rating &  & & & & & & & & & \\
 & & & & & & & & & &  \\
2. Male & 0.29 &  & & & & & & & & \\
 & (0.00) & & & & & & & & & \\
3. Female & -0.24 & -0.77 &  & & & & & & & \\
 & (0.00) & (0.00) & & & & & & & & \\
4. Non-binary/Self-Describe & -0.02 & -0.14 & -0.53 &  & & & & & & \\
 & (0.77) & (0.04) & (0.00) & & & & & & & \\
5. Student Status & 0.02 & -0.09 & 0.04 & 0.05 &  & & & & & \\
 & (0.82) & (0.16) & (0.50) & (0.41) & & & & & & \\
6. Age & 0.11 & -0.01 & 0.07 & -0.10 & -0.51 &  & & & & \\
 & (0.09) & (0.93) & (0.31) & (0.15) & (0.00) & & & & & \\
7. Intensity of Use& 0.48 & 0.18 & -0.16 & 0.01 & 0.17 & -0.05 &  & & & \\
 & (0.00) & (0.01) & (0.01) & (0.93) & (0.01) & (0.49) & & & & \\
8. LLM Services/Platforms & 0.38 & 0.19 & -0.21 & 0.07 & -0.06 & 0.12 & 0.46 & & & \\
 & (0.00) & (0.00) & (0.00) & (0.30) & (0.37) & (0.07) & (0.00) & & & \\
9. Device/Interface combinations & 0.42 & 0.15 & -0.19 & 0.09 & 0.01 & 0.10 & 0.50 & 0.68 & & \\
 & (0.00) & (0.02) & (0.00) & (0.16) & (0.85) & (0.12) & (0.00) & (0.00) & & \\
10. Personal-Oriented Use & 0.44 & 0.12 & -0.19 & 0.13 & -0.01 & 0.13 & 0.49 & 0.54 & 0.54 &  \\
 & (0.00) & (0.07) & (0.00) & (0.04) & (0.83) & (0.05) & (0.00) & (0.00) & (0.00) & \\
11. Task-Oriented Use & 0.31 & 0.16 & -0.10 & -0.07 & 0.07 & 0.08 & 0.30 & 0.17 & 0.34 & 0.20 \\
 & (0.00) & (0.01) & (0.15) & (0.31) & (0.28) & (0.23) & (0.00) & (0.01) & (0.00) & (0.00) \\
\hline
\end{tabular}
}
\caption{Pearson correlations among regression variables for LLM users ($N=231$). $p$-values are shown in parentheses. Purpose dimension rows are indicators for membership in each group.}
\label{tab:pearsoncorrelation}
\end{table}
\clearpage
\section{Generalized Ordinal Logistic Regressions (Models 1-6)}
\label{sec:regressionModels}
\begin{table}[htbp]
\centering
\begin{tabular}{p{5cm}cccc}
\toprule
VARIABLES & Strongly Harm & Somewhat Harm & Neither & Somewhat Benefit \\
\midrule
Women \textit{(ref. = Men)} & $-$1.64$^{***}$ & $-$1.64$^{***}$ & $-$1.64$^{***}$ & $-$1.64$^{***}$ \\
 & (0.35) & (0.35) & (0.35) & (0.35) \\
Non-binary/Self-Describe \textit{(ref. = Men)} & $-$1.40$^{**}$ & $-$1.40$^{**}$ & $-$1.40$^{**}$ & $-$1.40$^{**}$ \\
 & (0.48) & (0.48) & (0.48) & (0.48) \\
Student Status \textit{(ref. = Student)} & 0.49 & 0.49 & 0.49 & 0.49 \\
 & (0.28) & (0.28) & (0.28) & (0.28) \\
Age & 0.14$^{*}$ & 0.14$^{*}$ & 0.14$^{*}$ & 0.14$^{*}$ \\
 & (0.06) & (0.06) & (0.06) & (0.06) \\
Constant & 0.14 & $-$1.91 & $-$2.25 & $-$3.92$^{**}$ \\
 & (1.41) & (1.41) & (1.42) & (1.43) \\
\midrule
Observations & 231 & 231 & 231 & 231 \\
Log Likelihood & $-$323.4 & $-$323.4 & $-$323.4 & $-$323.4 \\
LR $\,\chi^2$ & 28.06 & 28.06 & 28.06 & 28.06 \\
\bottomrule
\multicolumn{5}{l}{\footnotesize Standard errors in parentheses} \\
\multicolumn{5}{l}{\footnotesize $^{*}$ p$<$0.05, $^{**}$ p$<$0.01, $^{***}$ p$<$0.001} \\
\end{tabular}
\caption{Generalized ordered logistic regression of SI evaluation rating, Model 1: demographics (N=231), presenting log-odds coefficients with standard errors in parentheses. A positive coefficient indicates that an increase in the predictor is associated with higher odds of a favorable rating relative to a lower value of that predictor. All predictors met the proportional-odds assumption, so their coefficients are constant across columns. Reference categories in parentheses.}
\label{tab:model1}
\end{table}

\begin{table}[htbp]
\centering
\begin{tabular}{p{5cm}cccc}
\toprule
VARIABLES & Strongly Harm & Somewhat Harm & Neither & Somewhat Benefit \\
\midrule
Women & $-$1.41$^{***}$ & $-$1.41$^{***}$ & $-$1.41$^{***}$ & $-$1.41$^{***}$ \\
 & (0.36) & (0.36) & (0.36) & (0.36) \\
Non-binary/Self-Describe & $-$1.65$^{**}$ & $-$1.65$^{**}$ & $-$1.65$^{**}$ & $-$1.65$^{**}$ \\
 & (0.52) & (0.52) & (0.52) & (0.52) \\
Student Status & 0.38 & 0.38 & 0.38 & 0.38 \\
 & (0.30) & (0.30) & (0.30) & (0.30) \\
Age & 0.09 & 0.09 & 0.09 & 0.09 \\
 & (0.06) & (0.06) & (0.06) & (0.06) \\
Total LLM Services/Platforms & 0.32$^{*}$ & 0.32$^{*}$ & 0.32$^{*}$ & 0.32$^{*}$ \\
 & (0.13) & (0.13) & (0.13) & (0.13) \\
Total Device-Interface Combinations & 0.50$^{***}$ & 0.50$^{***}$ & 0.50$^{***}$ & 0.50$^{***}$ \\
 & (0.14) & (0.14) & (0.14) & (0.14) \\
Constant & $-$0.39 & $-$2.56 & $-$2.94$^{*}$ & $-$4.95$^{**}$ \\
 & (1.45) & (1.45) & (1.45) & (1.48) \\
\midrule
Observations & 231 & 231 & 231 & 231 \\
Log Likelihood & $-$299.1 & $-$299.1 & $-$299.1 & $-$299.1 \\
LR $\,\chi^2$ & 76.67 & 76.67 & 76.67 & 76.67 \\
\bottomrule
\multicolumn{5}{l}{\footnotesize Standard errors in parentheses} \\
\multicolumn{5}{l}{\footnotesize $^{*}$ p$<$0.05, $^{**}$ p$<$0.01, $^{***}$ p$<$0.001} \\
\end{tabular}
\caption{Generalized ordered logistic regression of SI evaluation rating, Model 2: demographics and breadth of access (N=231). Notation as in Table~\ref{tab:model1}.}
\label{tab:model2}
\end{table}

\begin{table}[htbp]
\centering
\begin{tabular}{p{5cm}cccc}
\toprule
VARIABLES & Strongly Harm & Somewhat Harm & Neither & Somewhat Benefit \\
\midrule
Women & $-$1.22$^{**}$ & $-$1.22$^{**}$ & $-$1.22$^{**}$ & $-$1.22$^{**}$ \\
 & (0.37) & (0.37) & (0.37) & (0.37) \\
Non-binary/Self-Describe & $-$1.14$^{*}$ & $-$1.14$^{*}$ & $-$1.14$^{*}$ & $-$1.14$^{*}$ \\
 & (0.51) & (0.51) & (0.51) & (0.51) \\
Student Status & 0.12 & 0.12 & 0.12 & 0.12 \\
 & (0.30) & (0.30) & (0.30) & (0.30) \\
Age & 0.11 & 0.11 & 0.11 & 0.11 \\
 & (0.06) & (0.06) & (0.06) & (0.06) \\
Intensity of Use & 0.83$^{**}$ & 0.96$^{***}$ & 1.16$^{***}$ & 2.22$^{***}$ \\
 & (0.31) & (0.20) & (0.21) & (0.35) \\
Constant & 0.77 & $-$1.38 & $-$1.75 & $-$4.25$^{**}$ \\
 & (1.47) & (1.47) & (1.47) & (1.49) \\
\midrule
Observations & 231 & 231 & 231 & 231 \\
Log Likelihood & $-$288.5 & $-$288.5 & $-$288.5 & $-$288.5 \\
LR $\,\chi^2$ & 97.95 & 97.95 & 97.95 & 97.95 \\
\bottomrule
\multicolumn{5}{l}{\footnotesize Standard errors in parentheses} \\
\multicolumn{5}{l}{\footnotesize $^{*}$ p$<$0.05, $^{**}$ p$<$0.01, $^{***}$ p$<$0.001} \\
\end{tabular}
\caption{Generalized ordered logistic regression of SI evaluation rating, Model 3: demographics and intensity of use (N=231). Notation as in Table~\ref{tab:model1}. Intensity violated the proportional-odds assumption, thus its variation is unconstrained across Likert categories.}
\label{tab:model3}
\end{table}

\begin{table}[htbp]
\centering
\begin{tabular}{p{5cm}cccc}
\toprule
VARIABLES & Strongly Harm & Somewhat Harm & Neither & Somewhat Benefit \\
\midrule
Women & $-$1.22$^{**}$ & $-$1.22$^{**}$ & $-$1.22$^{**}$ & $-$1.22$^{**}$ \\
 & (0.37) & (0.37) & (0.37) & (0.37) \\
Non-binary/Self-Describe & $-$1.34$^{*}$ & $-$1.34$^{*}$ & $-$1.34$^{*}$ & $-$1.34$^{*}$ \\
 & (0.53) & (0.53) & (0.53) & (0.53) \\
Student Status & 0.15 & 0.15 & 0.15 & 0.15 \\
 & (0.31) & (0.31) & (0.31) & (0.31) \\
Age & 0.09 & 0.09 & 0.09 & 0.09 \\
 & (0.06) & (0.06) & (0.06) & (0.06) \\
Total LLM Services/Platforms & 0.17 & 0.17 & 0.17 & 0.17 \\
 & (0.13) & (0.13) & (0.13) & (0.13) \\
Total Device-Interface Combinations & 0.29 & 0.29 & 0.29 & 0.29 \\
 & (0.15) & (0.15) & (0.15) & (0.15) \\
Intensity of Use & 0.61 & 0.66$^{**}$ & 0.84$^{***}$ & 1.82$^{***}$ \\
 & (0.32) & (0.22) & (0.23) & (0.38) \\
Constant & 0.42 & $-$1.77 & $-$2.15 & $-$4.72$^{**}$ \\
 & (1.48) & (1.48) & (1.48) & (1.51) \\
\midrule
Observations & 231 & 231 & 231 & 231 \\
Log Likelihood & $-$282.9 & $-$282.9 & $-$282.9 & $-$282.9 \\
LR $\,\chi^2$ & 109.2 & 109.2 & 109.2 & 109.2 \\
\bottomrule
\multicolumn{5}{l}{\footnotesize Standard errors in parentheses} \\
\multicolumn{5}{l}{\footnotesize $^{*}$ p$<$0.05, $^{**}$ p$<$0.01, $^{***}$ p$<$0.001} \\
\end{tabular}
\caption{Generalized ordered logistic regression of SI evaluation rating, Model 4: demographics, intensity of use, and breadth of access (N=231). Notation as in Table~\ref{tab:model1}.}
\label{tab:model4}
\end{table}

\begin{table}[htbp]
\centering
\begin{tabular}{lcccc}
\toprule
VARIABLES & Strongly Harm & Somewhat Harm & Neither & Somewhat Benefit \\
\midrule
Women & -1.39$^{***}$ & -1.39$^{***}$ & -1.39$^{***}$ & -1.39$^{***}$ \\
 & (0.37) & (0.37) & (0.37) & (0.37) \\
Non-binary/Self-Describe & -1.58$^{**}$ & -1.58$^{**}$ & -1.58$^{**}$ & -1.58$^{**}$ \\
 & (0.53) & (0.53) & (0.53) & (0.53) \\
Student Status& 0.30 & 0.30 & 0.30 & 0.30 \\
 & (0.30) & (0.30) & (0.30) & (0.30) \\
Age & 0.08 & 0.08 & 0.08 & 0.08 \\
 & (0.06) & (0.06) & (0.06) & (0.06) \\
Personal-Oriented Use & 2.46$^{***}$ & 2.46$^{***}$ & 2.46$^{***}$ & 2.46$^{***}$ \\
 & (0.41) & (0.41) & (0.41) & (0.41) \\
Task-Oriented Use & 0.81$^{**}$ & 0.81$^{**}$ & 0.81$^{**}$ & 0.81$^{**}$ \\
 & (0.28) & (0.28) & (0.28) & (0.28) \\
Constant & 0.98 & -1.24 & -1.64 & -3.68$^{**}$ \\
 & (1.45) & (1.45) & (1.46) & (1.47) \\
\midrule
Observations & 231 & 231 & 231 & 231 \\
Log Likelihood & -295.8 & -295.8 & -295.8 & -295.8 \\
LR $\chi2$ & 83.26 & 83.26 & 83.26 & 83.26 \\
\bottomrule
\multicolumn{5}{l}{\footnotesize Standard errors in parentheses} \\
\multicolumn{5}{l}{\footnotesize $^{*}$ $p<0.05$, $^{**}$ $p<0.01$, $^{***}$ $p<0.001$} \\
\end{tabular}
\caption{Generalized ordered logistic regression of SI evaluation rating, Model 5: demographics and purpose of use Bartlett factor scores ($N=231$). Notation as in Table~\ref{tab:model1}.}
\label{tab:model5}
\end{table}

\begin{table}[htbp]
\centering
\begin{tabular}{lcccc}
\toprule
VARIABLES & Strongly Harm & Somewhat Harm & Neither & Somewhat Benefit \\
\midrule
Women & -1.15$^{**}$ & -1.15$^{**}$ & -1.15$^{**}$ & -1.15$^{**}$ \\
 & (0.38) & (0.38) & (0.38) & (0.38) \\
Non-binary/Self-Describe & -1.34$^{*}$ & -1.34$^{*}$ & -1.34$^{*}$ & -1.34$^{*}$ \\
 & (0.55) & (0.55) & (0.55) & (0.55) \\
Student Status & 0.14 & 0.14 & 0.14 & 0.14 \\
 & (0.31) & (0.31) & (0.31) & (0.31) \\
Age & 0.07 & 0.07 & 0.07 & 0.07 \\
 & (0.06) & (0.06) & (0.06) & (0.06) \\
LLM Services/Platforms & 0.14 & 0.14 & 0.14 & 0.14 \\
 & (0.14) & (0.14) & (0.14) & (0.14) \\
Device-Interface Combinations & 0.15 & 0.15 & 0.15 & 0.15 \\
 & (0.16) & (0.16) & (0.16) & (0.16) \\
Intensity of Use & 0.48 & 0.50$^{*}$ & 0.69$^{**}$ & 1.66$^{***}$ \\
 & (0.33) & (0.23) & (0.24) & (0.40) \\ 
Personal-Oriented Use & 1.20$^{*}$ & 1.20$^{*}$ & 1.20$^{*}$ & 1.20$^{*}$ \\
 & (0.48) & (0.48) & (0.48) & (0.48) \\
Task-Oriented Use & 0.60$^{*}$ & 0.60$^{*}$ & 0.60$^{*}$ & 0.60$^{*}$ \\
 & (0.30) & (0.30) & (0.30) & (0.30) \\
Constant & 0.71 & -1.54 & -1.93 & -4.58$^{**}$ \\
 & (1.51) & (1.51) & (1.51) & (1.53) \\
\midrule
Observations & 231 & 231 & 231 & 231 \\
Log Likelihood & -277.6 & -277.6 & -277.6 & -277.6 \\
LR $\chi2$ & 119.8 & 119.8 & 119.8 & 119.8 \\
\bottomrule
\multicolumn{5}{l}{\footnotesize Standard errors in parentheses} \\
\multicolumn{5}{l}{\footnotesize $^{*}$ $p<0.05$, $^{**}$ $p<0.01$, $^{***}$ $p<0.001$} \\
\end{tabular}
\caption{Generalized ordered logistic regression of SI evaluation rating, Model 6: demographics, intensity of use, breadth of access, and purpose of use Bartlett factor scores ($N=231$). Notation as in Table~\ref{tab:model1}.}
\label{tab:model6}
\end{table}
\clearpage
\section{Variance Inflation Factors for Regression Predictors}
\label{sec:VIF}
\begin{table}[H]
\centering
\begin{tabular}{lc}
\hline
\textbf{Variable} & \textbf{VIF} \\
\hline
LLM Services/Platforms        & 2.14 \\
Device/Interface Combinations & 2.31 \\
Intensity of use     & 1.63\\
Personal-Oriented Use   & 1.69 \\
Task-Oriented Use  & 1.22 \\
\textbf{Gender \textit{(ref. = Men)}} & \\
\quad Female                  & 1.51 \\
\quad Non-binary/Self-Describe & 1.46 \\
Student Status                 & 1.45 \\
Age                            & 1.44 \\
\hline
\textbf{Mean VIF} & \textbf{1.65} \\
\hline
\end{tabular}
\caption{Variance inflation factors (VIF) for regression predictors in Model 6 (N=231). Reference categories in parentheses.}
\label{VIFTable}
\end{table}
\section{Likelihood Ratio Test Comparisions Between Regression Models}
\label{sec:likelihood}
\vspace{6pt}
\begin{longtable}{L{5cm} r r r}
\toprule
\textbf{Model Comparison} & \textbf{$\Delta$ $LR\,\chi^2$} & \textbf{df} & \textbf{$p$ value} \\
\midrule
\endfirsthead
Model 1 vs Model 2 & 48.61 & 2 & p < 0.001 \\
Model 1 vs Model 3 & 69.89 & 4 & p < 0.001\\

Model 1 vs Model 4 & 81.11 & 6 & p < 0.001 \\

Model 1 vs Model 5 & 55.20 & 2 & p < 0.001\\

Model 1 vs Model 6 & 91.71 & 8 & p < 0.001\\

Model 2 vs Model 4 & 32.50 & 4 & p < 0.001 \\

Model 3 vs Model 4 & 11.22 & 2 & p = 0.004\\

Model 4 vs Model 6 & 10.60 & 2 & p = 0.005\\
  
Model 5 vs Model 6 & 36.51 & 6 & p < 0.001 \\

\midrule
\multicolumn{3}{l}{\textit{n\,=\,231}} \\
\caption{Likelihood-ratio tests comparing nested regression models (N=231). $\Delta\text{LR } \chi^2$ is twice the difference in log likelihoods; df is the number of added parameters.}
\label{table:LRTest}
\end{longtable}

\clearpage
\section{Odds Ratios From Generalized Logistic Regression (Models 1-6)}
\label{sec:odds}
\begin{figure}[h!]
    \centering
     \includegraphics[width=\linewidth, trim={0cm 0cm 0 0cm},clip]{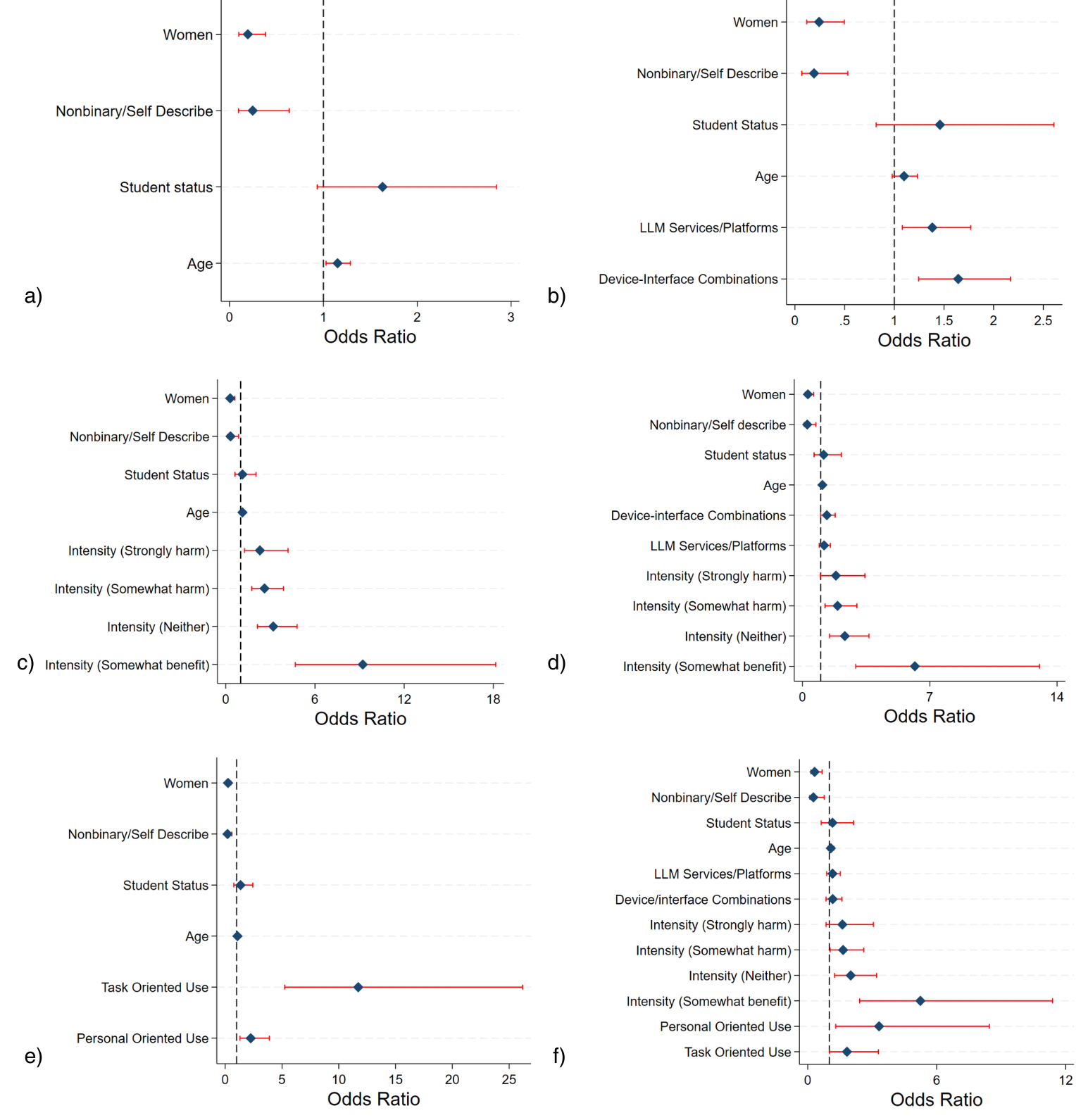}
        \captionsetup{font=small}
        \caption{\centering Odds ratios with 95\% confidence interval from generalized logistic regression models of the SI evaluation rating among LLM users (N=231) (panels a-f represent regression models 1-6 respectively)}
        \label{fig:oddsratios_grid}
\end{figure}

\end{document}